\documentclass[aps,prl,reprint,amsmath,amssymb,longbibliography,nofootinbib]{revtex4-2}
\usepackage{graphicx}
\usepackage{xcolor}
\definecolor{linktone}{RGB}{20,73,111}
\usepackage[colorlinks=true,allcolors=linktone,pdfencoding=auto]{hyperref}

\providecommand{\dd}{\mathrm{d}}
\providecommand{\e}{\mathrm{e}}
\providecommand{\sph}{\mathbb S^2}
\providecommand{\tor}{\mathbb T^2}
\providecommand{\ket}[1]{\lvert #1\rangle}
\providecommand{\bra}[1]{\langle #1\rvert}
\providecommand{\avg}[1]{\langle #1\rangle}
\providecommand{\para}[1]{\par\noindent\textit{#1.}\,---\ignorespaces}

\newcommand{\ctnsAuthor}{Yijian Zou}
\newcommand{\ctnsTitle}{Efficient simulation of interacting quantum field theories with continuous tensor networks}
\hypersetup{pdftitle={\ctnsTitle},pdfauthor={\ctnsAuthor}}
\begin{document}

\title{\ctnsTitle}
\author{\ctnsAuthor}
\email{yijianzo@amazon.com}
\affiliation{Amazon Center for Quantum Computing, Pasadena, CA 91125, USA}
\thanks{This work was completed outside of Amazon.}
\begin{abstract}
We develop a variational Monte Carlo framework for simulating interacting quantum field theories with continuous tensor network states (cTNS).
In two spatial dimensions, we (i) design a local ultraviolet regulator that lets cTNS reproduce short-distance vacuum fluctuations and (ii) develop a non-Gaussian extension of cTNS whose zero-width limit enables efficient contraction by sampling the physical field directly.
Using Hamiltonian importance sampling, we extract both excitation spectra and three-point functions from a single ensemble of field configurations.
Near the Ising critical point of $(2+1)$-dimensional $\phi^4$ theory, we optimize a vacuum ansatz with only 13 variational parameters.
Our estimated lower bound on the ground-state fidelity exceeds $99.9\%$ on both the sphere and the square torus.
We resolve 38 conformal multiplets on the sphere and 25 levels across six momentum sectors on the torus.
On the sphere at $R=3$, the scaling dimensions and operator product coefficients of the leading scalars agree with conformal bootstrap predictions to within $0.8\%$.
\end{abstract}
\maketitle
\pdfbookmark[1]{Letter}{letter}

Determining the vacuum and low-lying excitations of an interacting quantum field theory (QFT) is a central problem in theoretical physics.
Several nonperturbative approaches start from the Hamiltonian formulation of QFT.
The truncated conformal space approach (TCSA) diagonalizes the Hamiltonian in a finite-dimensional subspace of states of a conformal field theory (CFT)~\cite{yurovTCSA,hogervorstTCSA}.
Related Hamiltonian truncation methods have been applied to interacting scalar fields in $(2+1)$ dimensions~\cite{ht,anand}.
Quantum simulation offers another route to studying vacuum properties, excitation spectra, and scattering processes~\cite{kokailSchwinger,jordanQFT}.

A variational approach seeks a family of wave functionals that approximate the vacuum by minimizing the energy.
Early work explored Gaussian and non-Gaussian trial wave functionals~\cite{stevensonGaussian,ibanezNonGaussian}.
More recently, tensor networks have provided systematic families of variational states for quantum fields~\cite{milstedQFT}.
In one spatial dimension, continuous matrix product states (cMPS) allow one to compute correlation functions through finite matrix operations~\cite{cmps,haegeman} and have been successfully applied to relativistic QFTs directly in the continuum~\cite{tilloyVariational,rcmps}.
Continuous tensor network states (cTNS) generalize this construction to higher spatial dimensions~\cite{tc}.

Two difficulties arise when using cTNS to study interacting relativistic QFTs.
The first concerns short-distance fluctuations.
As emphasized by Feynman~\cite{feynmanVariational}, even a trial state with the correct long-distance correlations can have infinite energy above the vacuum.
The second concerns contraction.
Gaussian cTNS admit analytical contraction~\cite{gctns,shacharQFT,rigobello}, but for a non-Gaussian cTNS even computing the norm involves solving an interacting field theory~\cite{tc}.

In this Letter, we address both difficulties and develop a variational Monte Carlo approach to interacting QFTs in two spatial dimensions.
We introduce a local ultraviolet regulator~\cite{magic} that allows a cTNS with finitely many Gaussian auxiliary fields to reproduce the short-distance behavior of the free vacuum.

We also extend cTNS to enable direct Monte Carlo sampling of the physical field.
A Gaussian kernel couples a non-Gaussian auxiliary field to the low physical modes.
In the zero-width limit the auxiliary field coincides with these modes, giving an explicit wave functional whose squared modulus provides the sampling weight.
Polynomial insertions select excited states with definite quantum numbers.
We can then use the same field configurations to compute excitation spectra and three-point functions.

We further develop a method to assess the accuracy of the variational vacuum.
Using Euclidean correlation functions and symmetry-resolved partition functions, we obtain a lower bound on its fidelity with the ground state of the regulated Hamiltonian.

We apply our approach to $(2+1)$-dimensional $\phi^4$ theory near the Ising critical point.
The three-dimensional Ising CFT provides precise benchmarks from the conformal bootstrap~\cite{elshowk,kos,bootstrap,fivepoint} and Monte Carlo simulations~\cite{caselle,mcising,qfeope}.
On the sphere, the state--operator correspondence relates energy gaps to scaling dimensions and matrix elements of local operators to operator product expansion (OPE) coefficients~\cite{cardy85,poland}.
Recent advances using the fuzzy sphere~\cite{fsreview,fuzzy,dedushenko,mother} have enabled accurate calculations of these quantities while preserving continuous rotational symmetry~\cite{lauchli,heavy,fsgens,fan,hu,fardelli}.
On the torus, universal energy gap ratios provide complementary benchmarks from lattice calculations~\cite{schuler}.

Starting from the continuum $\phi^4$ Hamiltonian, we study both geometries within the same variational framework.
With only 13 variational parameters, our estimated lower bound on the ground-state fidelity exceeds $99.9\%$ on both the sphere and the square torus.
We resolve 38 conformal multiplets on the sphere and 25 levels across six momentum sectors on the torus.
The scaling dimensions and OPE coefficients of the leading scalars agree with conformal bootstrap predictions to within $0.8\%$~\cite{bootstrap}.

\para{Continuous tensor network states}
In the construction of Tilloy and Cirac~\cite{tc}, each configuration of $D$ auxiliary fields $u_a$ on a surface $\Sigma$ specifies a product of coherent states of the physical field $\phi$.
Their superposition has wave functional
\begin{align}
 \Phi_{\rm loc}[\phi]&=\int\!\mathcal D u\,\e^{-S[u]}\exp\!\left[\int_\Sigma\!\dd A\,
 (j(u)\phi-\tfrac{\Lambda}{2}\phi^2)\right],
 \label{eq:positive}\\
 S[u]&=\int_\Sigma\!\dd A\,\left[
 \tfrac12\sum_{a=1}^D|\nabla_\Sigma u_a|^2+V_{\rm aux}(u)\right].
 \label{eq:auxaction}
\end{align}
Here $\dd A$ is the area element and $\Lambda$ is the oscillator frequency of the product vacuum.
For fixed functional forms of $V_{\rm aux}$ and $j$, $D$ plays a role analogous to the bond dimension of a lattice tensor network.
The potential $V_{\rm aux}$ sets the interactions among the auxiliary fields, and the source $j$ couples them to $\phi$.

\para{Short-distance fluctuations}
Expand $\phi=\sum_i\phi_iY_i$ in real orthonormal modes satisfying $-\nabla_\Sigma^2 Y_i=q_iY_i$.
For real $S$ and $j$, squaring Eq.~\eqref{eq:positive} gives a positive mixture of Gaussians.
At fixed auxiliary fields in the bra and ket, each $\phi_i$ has variance $1/(2\Lambda)$.
Fluctuations of the conditional mean can only increase it, so
\begin{equation}
 \operatorname{Var}(\phi_i)\ge\frac{1}{2\Lambda}.
 \label{eq:floor}
\end{equation}
The free Klein--Gordon vacuum of mass $\mu$ violates this bound at large $q_i$ since its variance is $1/(2\sqrt{q_i+\mu^2})$.

\begin{figure}[t]
\centering
\includegraphics[width=\columnwidth]{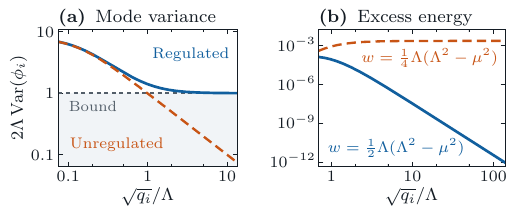}
\caption{Vacuum fluctuations and energy for $\Lambda=4$, $\mu=0.5$.
(a) The regulator restores the variance bound~\eqref{eq:floor}.
(b) Excess energy density in units of $\Lambda^3$ per unit $\ln(\sqrt{q_i}/\Lambda)$ for one auxiliary field with $V_{\rm aux}=pu^2/2$, $j=\sqrt{w}\,u$ and $p=w/(\Lambda-\mu)$.
Matching the $1/q_i$ correction gives a convergent integral (blue). Halving $w$ gives a logarithmic divergence (orange).}
\label{fig:tail}
\end{figure}

We therefore add a gradient term for the conjugate field $\pi$~\cite{magic},
\begin{equation}
 H_0=\frac12\int_\Sigma\!\dd A\,
 \left[\pi^2+\frac{|\nabla\pi|^2}{\Lambda^2}+|\nabla\phi|^2+\mu^2\phi^2\right].
 \label{eq:regulator}
\end{equation}
The coefficient of $\pi_i^2/2$ becomes $A_i=1+q_i/\Lambda^2$.
The free vacuum is Gaussian with coefficients $\alpha_i=\sqrt{(q_i+\mu^2)/A_i}$.
For $\Lambda>\mu$ its variance satisfies Eq.~\eqref{eq:floor} at every scale [Fig.~\ref{fig:tail}(a)],
\begin{equation}
 \operatorname{Var}_0(\phi_i)=\frac{1}{2\alpha_i}
 =\frac{1}{2\Lambda}\sqrt{\frac{q_i+\Lambda^2}{q_i+\mu^2}}.
 \label{eq:regvar}
\end{equation}

\para{Interacting Hamiltonian}
Since the variance in Eq.~\eqref{eq:regvar} tends to a constant, $\phi$ has divergent fluctuations at a point.
We therefore use $\chi=\sum_i\chi_iY_i$ with $\chi_i=\phi_i/A_i$ in the interaction. At large $q_i$,
\[
 \avg{\chi_i^2}_0\sim\frac{\Lambda^3}{2q_i^2},\qquad
 \avg{\chi_i^4}_0=3\avg{\chi_i^2}_0^2\sim\frac{3\Lambda^6}{4q_i^4}.
\]
In two dimensions the mode sum for $\avg{\chi(x)^2}_0$ does not diverge, so $\avg{\chi(x)^4}_0$ is also finite.
We study
\begin{equation}
 H=H_0+\int_\Sigma\!\dd A\,
 \left[\frac{m_\Sigma}{2}{:}\chi^2{:}
       +\frac{g}{4!}{:}\chi^4{:}\right].
 \label{eq:ham}
\end{equation}
The colons in Eq.~\eqref{eq:ham} denote normal ordering in the free planar vacuum, giving both geometries the same mass convention.
At small $q_i$, $\chi$ differs from $\phi$ only by derivative terms that preserve the $\mathbb Z_2$ symmetry $\phi\mapsto-\phi$.
We therefore expect Ising criticality as we tune $m_\Sigma$, which has units of mass squared.
We fix $(\Lambda,\mu,g)=(4,0.5,58)$.

\para{Gaussian auxiliary fields}
We extend Eq.~\eqref{eq:positive} to a mode-dependent Gaussian kernel $B_i$,
\begin{equation}
 \Phi_\theta[\phi]=\int\!\mathcal D u\,\e^{-S[u]}
 \exp\!\left[\sum_i\left(j_i(u)\phi_i-\tfrac{B_i}{2}\phi_i^2\right)\right].
 \label{eq:state}
\end{equation}
For Gaussian auxiliary modes $u_{ai}$ we take~\cite{tc,gctns,rigobello}
\[
 S[u]=\tfrac12\sum_{a,i}(q_i+p_a)u_{ai}^2,\qquad
 j_i(u)=\sum_a\sqrt{w_a}\,u_{ai}.
\]
Integrating out $u$ reduces Eq.~\eqref{eq:state} to
\begin{equation}
 \Phi_\theta[\phi]\propto
 \exp\!\left[-\tfrac12\sum_i(B_i-D_i)\phi_i^2\right],
 \label{eq:gaussian}
\end{equation}
where $D_i=\sum_a w_a/(q_i+p_a)$.

For high modes we set $B_i=\Lambda$.
The variance $1/[2(\Lambda-D_i)]$ then has the correct large-$q_i$ limit.
A mismatch at order $1/q_i$ would still give a logarithmically divergent excess energy [Fig.~\ref{fig:tail}(b)].
Matching Eq.~\eqref{eq:regvar} through this order requires $\sum_a w_a=\Lambda(\Lambda^2-\mu^2)/2$.
We use three-point Gauss--Jacobi quadrature. For $a=1,2,3$ the points and weights are
\[
 p_a=\mu^2+(\Lambda^2-\mu^2)\cos^2\!\frac{(2a-1)\pi}{14},
 \quad w_a=\frac{2\Lambda}{7}(p_a-\mu^2).
\]
This choice matches the free vacuum coefficient $\alpha_i$ through order $q_i^{-6}$ (Supplemental Material, Sec.~\hyperlink{sm:quadrature}{S1}).

\para{Ground-state ansatz}
Let $L$ contain complete multiplets of low modes $\phi^{<}$, with $\phi^{>}$ the remaining modes.
We introduce a non-Gaussian auxiliary field $\xi=\sum_{i\in L}\xi_iY_i$ with interaction $U_\theta(\xi)$.
We extend Eq.~\eqref{eq:auxaction} by allowing a spatially nonlocal action for $\xi$.
We choose the quadratic terms and sources in Eq.~\eqref{eq:state} so that integrating out $u$ gives the low-mode wave functional (Sec.~\hyperlink{sm:limit}{S1})
\[
 g_{\theta,\eta}(\phi^{<})\propto\int\!\dd^{|L|}\xi\,
 \e^{-|\xi-\phi^{<}|^2/(2\eta^2)}g_\theta(\xi).
\]
In the zero-width limit $\eta\to0^+$ the normalized state is
\begin{align}
 \Phi_\theta[\phi]&=\lim_{\eta\to0^+}\Phi_{\theta,\eta}[\phi]\notag\\
 &\propto\exp\!\Big[-\tfrac12\sum_{i\notin L}(\Lambda-D_i)(\phi_i^{>})^2\Big]g_\theta(\phi^{<}),
 \label{eq:band}\\
 g_\theta(\phi^{<})&=\exp\!\Big[-\tfrac12\sum_{i\in L}\alpha_i(\phi_i^{<})^2-U_\theta(\phi^{<})\Big].
 \label{eq:g}
\end{align}
The kernel enforces $\xi=\phi^{<}$, much like a copy tensor in a lattice correlator-product state~\cite{changlani,clark}.
This limit reproduces any square-integrable low-mode wave functional.
The Gaussian cTNS fixes the ultraviolet structure. We fix $\alpha_i$ by Eq.~\eqref{eq:regvar} and vary only $U_\theta$.

At first order in $g$, each quartic term in $U_\theta$ carries a factor $1/E$, where $E$ is the total excitation energy of the four quanta created by the interaction (End Matter~\hyperlink{end:first}{A}).
For $d\ge1$, we define the linear operator $\mathcal R$ by
\begin{equation}
 \mathcal R\,{:}\chi_{i_1}\cdots\chi_{i_d}{:}
 =\frac{{:}\chi_{i_1}\cdots\chi_{i_d}{:}}{\sum_{a=1}^d A_{i_a}\alpha_{i_a}},
 \qquad \mathcal R 1=0 .
 \label{eq:full}
\end{equation}
We normal order in the free vacuum on $\Sigma$ (Sec.~\hyperlink{sm:band}{S1}).
For the low field $\chi_L=\sum_{i\in L}\chi_iY_i$, let $V_d=\int_\Sigma\dd A\,{:}\chi_L^d{:}$.
Our initial variational ansatz is
\begin{equation}
 U_{\theta,0}=\sum_{d=2,4,\ldots,D_0}\sum_{k=1}^{K_0}
 b_{dk}(d\mu\,\mathcal R)^k V_d .
 \label{eq:expansion}
\end{equation}
Each basis function preserves $\mathbb Z_2$ parity and the spatial symmetries of $\Sigma$, including $\mathrm{SO}(3)$ on the sphere.
We use $D_0=6$ and $K_0=4$.

We systematically enlarge the variational family without introducing additional auxiliary fields.
Motivated by second-order perturbation theory, we construct a correction from the optimized polynomial $U_{*,0}$,
\begin{equation}
 U_\theta=U_{\theta,0}+c\,\mathcal W[U_{*,0}].
 \label{eq:corrected}
\end{equation}
We give a detailed derivation of the quadratic map $\mathcal W$ in End Matter~\hyperlink{end:add}{A}.
For stability at large fields, we multiply the wave functional by an additional factor that ensures normalizability (Supplemental Material, Sec.~\hyperlink{sm:guard}{S1}).
We optimize the twelve coefficients $b_{dk}$ jointly with $c$, for a total of 13 variational parameters.

\para{Monte Carlo contraction}
Integrating out $\phi^{>}$ gives the low-mode probability density
\[
 P_\theta(\phi^{<})=\frac{|g_\theta(\phi^{<})|^2}
 {\int\dd\phi^{<}\,|g_\theta(\phi^{<})|^2}.
\]
This density is nonnegative even for complex $g_\theta$.

Hamiltonian Monte Carlo (HMC)~\cite{hmc} samples a probability distribution $p(x)$ by interpreting $-\log p(x)$ as a potential energy, introducing fictitious momenta and evolving Hamilton's equations to propose new configurations. A Metropolis acceptance step ensures detailed balance.

We use Hamiltonian importance sampling~\cite{nealHIS}, a variant of HMC that assigns a weight to each trajectory. We modify it to reduce the cost per sample (Sec.~\hyperlink{sm:quartic}{S3}).

Each independent draw from a proposal distribution $Q$ gives a field configuration $\phi_s^{<}$ and a weight $w_s$. The weights convert averages over $Q$ into averages over $P_\theta$. For an observable $O$, we evaluate $O_{\rm loc}=\overline{(O\Phi_\theta)/\Phi_\theta}$, averaging over high modes after $O$ acts. Then
\begin{equation}\label{eq:probability}
\begin{aligned}
 \bra{\Phi_\theta}O\ket{\Phi_\theta}
 &=\avg{O_{\rm loc}}_{P_\theta}
 =\frac{\avg{w O_{\rm loc}}_Q}{\avg{w}_Q}\\
 &\simeq\frac{\sum_s w_s O_{\rm loc}(\phi_s^{<})}{\sum_s w_s}.
\end{aligned}
\end{equation}
We initialize $\theta$ by reducing the variance of $H_{\rm loc}$, then minimize $\avg{H}_\theta$ at each stage.

\begin{figure*}[t]
\centering
\includegraphics[width=\textwidth]{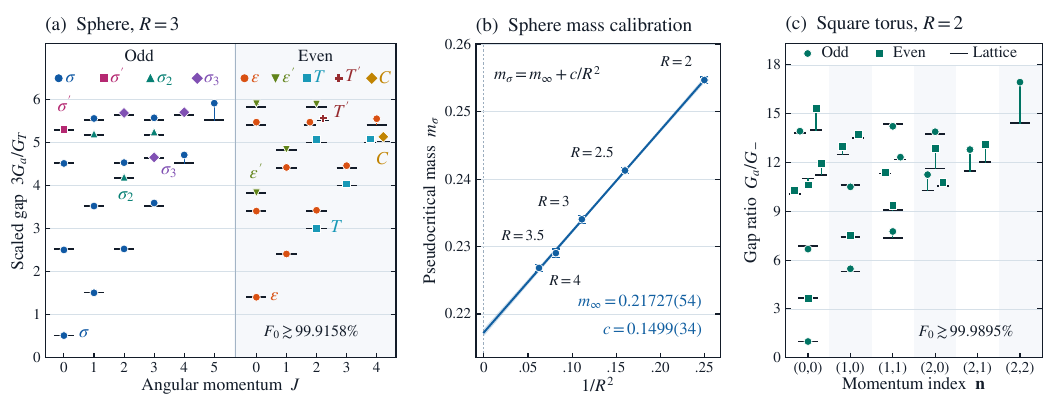}
\caption{Ising spectra and mass calibration. Parity refers to $\phi\mapsto-\phi$.
(a) Sphere spectrum at $K=13$. $F_0$ denotes the squared vacuum overlap. Colors and symbols group the multiplets by candidate primary. Subscripts denote spin, $C$ is the lowest even spin-four primary and primes label the next primary of the same spin and parity. Black bars mark CFT dimensions~\cite{bootstrap,lauchli,lightcone}.
(b) Sphere masses from the first $\sigma$ descendant spacing at $K=17$. The line is an inverse-variance fit to all five radii. The band gives one standard error.
(c) Square torus at $K=17$ with $m_\infty$ from (b). Gaps at momentum $2\pi\mathbf n/b$ are in units of the lowest odd gap $G_-$ at zero momentum. Black bars show lattice estimates~\cite{schuler}. In (a) and (c) we offset nearby levels horizontally. Vertical lines mark deviations. Error bars show one sampling standard error, conditional on $m_\infty$ in (c).}
\label{fig:spectra}
\end{figure*}

\para{Excitations}
After optimizing the ground state, we construct excited states of definite quantum numbers,
\begin{equation}
 \Psi[\phi;v]=\Phi_\theta[\phi]\sum_a v_a f_a(\phi^{<}).
 \label{eq:excitation}
\end{equation}
We assign each $f_a$ a grade, additive under multiplication, and keep all independent polynomials up to grade $K$.
On the sphere we assign grade $\ell+1$ to $\phi^{<}_{\ell m}$ with $q_\ell=\ell(\ell+1)/R^2$. Thus $1$ and $\phi^{<}_{00}$ have grades zero and one. The $\mathbb Z_2$-even scalar $(\phi^{<}_{00})^2$ and the $\mathbb Z_2$-odd vector $\phi^{<}_{1m}$ both have grade two.

We retain spatial parity $(-1)^J$ at spin $J$. For $J=2$, $\phi^{<}_{2m}$ has grade three. The grade-four polynomials are
\[
 \phi^{<}_{00}\phi^{<}_{2m},\qquad
 \int_\Sigma\!\dd A\,Y_{2m}\Big(\sum_{m'}\phi^{<}_{1m'}Y_{1m'}\Big)^2 .
\]
On a square torus of side $b$, the mode with momentum $2\pi(n_x,n_y)/b$ has grade $1+|n_x|+|n_y|$.

Let $\ket{f_a}$ denote the state with wave functional $f_a(\phi^{<})\Phi_\theta[\phi]$. Its low-mode density is proportional to $|f_a|^2P_\theta$. We reuse the samples in Eq.~\eqref{eq:probability} since
\[
 \bra{f_a}O\ket{f_b}=\bra{\Phi_\theta}f_a^*O f_b\ket{\Phi_\theta}.
\]
Minimizing $\bra{\Psi}H\ket{\Psi}/\langle\Psi|\Psi\rangle$ subject to orthogonality to lower states gives the equation for $v_a$~\cite{zou18,tangent}
\begin{equation}
 \sum_b\bra{f_a}H\ket{f_b}v_b=E\sum_b\langle f_a|f_b\rangle v_b .
 \label{eq:ritz}
\end{equation}
To limit downward bias, we select low-energy states on one set of fields and rediagonalize $H$ in their span on independent fields (Supplemental Material, Sec.~\hyperlink{sm:spectra}{S3}).

\para{Locating the Ising transition}
At criticality the sphere gaps $G_a=E_a-E_0$ approach $v\Delta_a/R$, where $v$ is the velocity and $\Delta_a$ the scaling dimension. The lowest even spin-two state corresponds to the stress tensor $T$ of dimension three~\cite{fuzzy}. Thus $3G_a/G_T$ approaches $\Delta_a$.

The first spin-one descendant of $\sigma$ lies one unit higher in dimension. We determine $m_\sigma(R)$ by imposing $3(G_{\partial\sigma}-G_\sigma)/G_T=1$ at grade $K=17$. To allow for a curvature coupling~\cite{qfe}, we fit the five spheres in Fig.~\ref{fig:spectra}(b) to
\begin{equation}
 m_\sigma(R)=m_\infty+\frac{c}{R^2}
 =0.21727(54)+\frac{0.1499(34)}{R^2}.
 \label{eq:mass}
\end{equation}
We use the intercept $m_\infty$ on the flat torus, fixing its Hamiltonian from the sphere spectrum alone.

\para{Vacuum fidelity}
We test the fidelity $F_0=|\langle 0|\psi_\theta\rangle|^2$ between the optimized variational state $\ket{\psi_\theta}$, with wave functional $\Phi_\theta$, and the true ground state $\ket{0}$.
Following the lattice field theory literature~\cite{heinzlOverlap}, we use Euclidean time evolution to probe this overlap.

Let $D_H=H-E_*$ for a reference energy $E_*$ and define the residual $\ket{r}=D_H\ket{\psi_\theta}$. If the first excited energy in the vacuum sector satisfies $E_1-E_*\ge\gamma>0$, then
\begin{equation}\label{eq:loss}
 1-F_0\le a\langle r|r\rangle+b_0\bra{r}\e^{-tD_H}\ket{r}.
\end{equation}
For $t>0$ we choose $a,b_0\ge0$ so that $x^{-2}\le a+b_0\e^{-tx}$ for $x\ge\gamma$. The energy variance, a standard measure of eigenstate quality, can be dominated by high energies. The exponential suppresses their contribution to the second term.

To bound $E_1-E_*$, we use the vacuum-sector trace $Z(\tau)=\operatorname{Tr}_{\rm sec}\e^{-\tau D_H}$ and the mean shifted energy $e=\langle D_H\rangle$ of a trial state in this sector. Since $e\ge E_0-E_*$, subtracting $\e^{-\tau e}$ from $Z(\tau)$ leaves at least the contribution of the first excited state.
We obtain $Z$ from a Monte Carlo estimate of the free-energy difference between the interacting and free theories (\hyperlink{end:trace}{End Matter}). We also sample the low-mode residual and its Euclidean correlation, bounding the high modes separately. Using one-sided upper limits $Z_U$ and $e_U$ on $Z(\tau)$ and $e$, we obtain
\begin{equation}\label{eq:threshold}
 E_1-E_*\ge\gamma=-\frac{1}{\tau}\log\!\left[Z_U-\e^{-\tau e_U}\right].
\end{equation}

We evaluate the vacuum fidelity on the $R=3$ sphere at $m_{\sph}=0.235$ and the $R=2$ torus at $m_{\tor}=m_\infty$. Both vacua use one correction. Our statistical lower estimates (Supplemental Material, Sec.~\hyperref[sm:sec4]{S4}) are
\begin{equation}
 F_0\gtrsim
 \begin{cases}
 99.9158\% & (\sph,\,R=3),\\
 99.9895\% & (\tor,\,R=2).
 \end{cases}
 \label{eq:fidelity}
\end{equation}

\begin{samepage}
\para{Sphere spectrum}
At $R=3$ and $m_{\sph}=0.235$ we use $K=13$ for Fig.~\ref{fig:spectra}(a) and Table~\ref{tab:scalars}. We observe all 38 excited multiplets expected below $\Delta=6$ in the sectors with spatial parity $(-1)^J$ (Supplemental Table~\ref{sm:tab:spectrum}).
\par\end{samepage}

\para{Torus spectrum}
On the square torus of side $b=2\sqrt{\pi}R$ at $R=2$, we resolve 25 levels across six momentum sectors at $K=17$ [Fig.~\ref{fig:spectra}(c) and Supplemental Table~\ref{sm:tab:torus}].
We express all gaps in units of $G_-$, the gap from the ground state to the lowest $\mathbb Z_2$-odd state at zero momentum.
The largest discrepancy with the square-lattice estimates~\cite{schuler} occurs at $\mathbf n=(2,2)$, where we find $16.943(13)$ compared with $14.42$.
Here $2\pi|\mathbf n|/b\simeq0.63\Lambda$, so we expect appreciable effects from the ultraviolet regulator.

At zero momentum, we find $G_+/G_-=3.6265(32)$ for the first even excitation and $G_{-,2}/G_-=6.682(6)$ for the second odd excitation. These ratios lie $1.45\%$ and $2.47\%$ below the square-lattice estimates. For the same torus geometry, extrapolations from the square and square-octagon lattices differ by $2.4\%$ and $2.0\%$, respectively [Fig.~2 of Ref.~\cite{schuler}]. The spread between lattices is comparable to these deviations (Supplemental Material, Sec.~\hyperref[sm:sec2]{S2}).

\para{Scalar OPE coefficients}
On the sphere the leading CFT contributions to $\phi_{00}$ and $(\chi^2)_{00}=\int_{\sph}\dd A\,Y_{00}{:}\chi^2{:}$ are proportional to $\int_{\sph}\dd A\,\sigma$ and $\int_{\sph}\dd A\,\epsilon$, respectively, after subtracting the identity in the even sector.
For $a=\sigma,\epsilon$ we use~\cite{hu,fardelli}
\begin{equation}
\begin{aligned}
 \lambda_{\sigma\sigma\epsilon}(R)
 &=\left|\frac{\langle\sigma|\phi_{00}|\epsilon\rangle}{\langle0|\phi_{00}|\sigma\rangle}\right|,\\
 \lambda_{a\epsilon a}(R)
 &=\frac{\langle a|(\chi^2)_{00}|a\rangle-\langle0|(\chi^2)_{00}|0\rangle}
 {|\langle0|(\chi^2)_{00}|\epsilon\rangle|}.
\end{aligned}
\label{eq:ope}
\end{equation}
Permutation symmetry gives $\lambda_{\sigma\sigma\epsilon}=\lambda_{\sigma\epsilon\sigma}$ in the CFT. At $R=3$ the two estimates differ by $0.0106(50)$ (Table~\ref{tab:scalars}).

\para{Discussion}
We developed a variational Monte Carlo approach to interacting quantum field theories in two spatial dimensions using cTNS.
We introduced a local ultraviolet regulator that allows a cTNS with finitely many Gaussian auxiliary fields to reproduce the short-distance behavior of the free vacuum.
We constructed non-Gaussian cTNS whose contraction in the zero-width limit reduces to sampling the physical field with a nonnegative weight.
Starting from perturbation theory, we used the Schr\"odinger equation to systematically enlarge the variational family.
We also developed a method to bound the ground-state fidelity using Euclidean correlation functions and symmetry-resolved partition functions.

We applied this approach to the Ising critical point on the sphere and the square torus.
With just 13 variational parameters, our estimated lower bound on the ground-state fidelity exceeds $99.9\%$ on both geometries.
On the sphere, the same samples yield energies and three-point functions.
At $R=3$, the two scalar dimensions and three OPE estimates differ from bootstrap predictions by $0.25\%$ to $0.75\%$.

It is striking that just 13 variational parameters suffice to achieve such a high fidelity.
Even a two-parameter ansatz for $U_\theta$, consisting of a quadratic and a quartic term in filtered fields, reproduces the low-energy spectrum with all 38 multiplets (Supplemental Material, Sec.~\hyperref[sm:alternatives]{S5}).

The original cTNS construction of Tilloy and Cirac~\cite{tc} allows a local nonquadratic potential $V_{\rm aux}$.
For real couplings, integrating out $\phi$ gives a positive weight for the auxiliary fields in the bra and ket, which we can sample by HMC.
On the sphere we used an eight-parameter local potential and a fixed nonlocal Gaussian kernel in Eq.~\eqref{eq:state}.
This ansatz also reproduces the low-lying Ising spectrum and scalar OPE coefficients (Supplemental Material, Sec.~\hyperref[sm:sec6]{S6}).
For fermionic theories, however, the overlap between the fermionic states associated with different auxiliary-field configurations need not be positive, leading to a potential sign problem.

An $N$-component scalar field would let us study the $O(N)$ Wilson--Fisher fixed points~\cite{deyotwo,han,deyothree,guoon}.
In Gross--Neveu--Yukawa theory, we could associate a fermionic Gaussian state with each configuration of the physical scalar field.
This would let us evaluate fermion correlations analytically at fixed scalar field and average over the sampled configurations.
In lattice gauge theories, related approaches sample the physical gauge field~\cite{zoharmc,bender}.
Extending this strategy to gauged cTNS~\cite{roose} requires preserving Gauss's law at finite cutoff.

For bosonic theories, our method enables a systematic study of renormalization group flows between quantum field theories.
For example, in critical $\phi^4$ theory at weak bare coupling, increasing $gR$ would let us track how the renormalized $\phi^3$ operator evolves from a free primary to a descendant of $\sigma$ at the Ising fixed point~\cite{rychkovtan,anand}.

\begin{table}[htbp]
\caption{Scalar conformal data on the sphere at $R=3$, $m_{\sph}=0.235$ and $K=13$. The last column gives the signed relative deviations from the bootstrap~\cite{bootstrap}, computed before rounding. Parentheses give one sampling standard error. All five entries use the same $24\,576$ fields (Supplemental Material, Sec.~\hyperref[sm:sec2]{S2}).}
\label{tab:scalars}
\begin{ruledtabular}
\begin{tabular}{lccc}
 & $R=3$ & Bootstrap & Diff.\ (\%)\\
\hline
$\Delta_\sigma$ & $0.5153(17)$ & $0.518149$ & $-0.54$\\
$\Delta_\epsilon$ & $1.4059(51)$ & $1.412625$ & $-0.47$\\
$\lambda_{\sigma\sigma\epsilon}$ & $1.0546(26)$ & $1.051854$ & $+0.26$\\
$\lambda_{\sigma\epsilon\sigma}$ & $1.0440(58)$ & $1.051854$ & $-0.75$\\
$\lambda_{\epsilon\epsilon\epsilon}$ & $1.529(20)$ & $1.532443$ & $-0.25$\\
\end{tabular}
\end{ruledtabular}
\end{table}

\par\noindent\textit{Data availability.} Code and data analysis are available at \url{https://github.com/yijian-physics/cPEPS}.

\begin{acknowledgments}
\noindent\textit{Acknowledgments.}
Y.Z.\ acknowledges Zheng Zhou, Yin-Chen He and Davide Gaiotto for their prior collaboration on the fuzzy sphere, which inspired this work.
Y.Z.\ acknowledges Ashley Milsted and Yin-Chen He for providing useful feedback on the manuscript.
\mbox{OpenAI's} GPT-6 Astra and GPT-6.3 Astra assisted with numerical implementation, analysis, figure preparation and manuscript drafting.
\end{acknowledgments}

\bibliography{references}

\onecolumngrid
\clearpage
\nocite{ishida,zhangHMC,forceMatch,lechner,beskos,dellaMorteTrace}
\begin{center}
\pdfbookmark[1]{End Matter}{ctns-endmatter}
\textbf{End Matter}
\end{center}
\twocolumngrid

\section*{A. Construction of the vacuum ansatz}

The inverse excitation energies in Eq.~\eqref{eq:expansion} appear at first order in the interaction. At second order the kinetic energy generates the quadratic map in Eq.~\eqref{eq:corrected}.

\hypertarget{end:terms}{}\para{Free excitations}
Let $\Phi_{\rm free}$ be the vacuum of $H_0$ with energy $E_{0,\rm free}$. Consider the wave functional $f\Phi_{\rm free}$, where $f=f(\{\phi_i\})$ is a polynomial in the mode amplitudes $\phi_i$. With $\partial_i=\partial/\partial\phi_i$, we have $\partial_i\Phi_{\rm free}=-\alpha_i\phi_i\Phi_{\rm free}$. The product rule then gives
\[
\begin{aligned}
 (H_0-E_{0,\rm free})(f\Phi_{\rm free})&=(\mathcal L f)\Phi_{\rm free},\\
 \mathcal L&=\sum_i A_i\left(\alpha_i\phi_i\partial_i-\tfrac12\partial_i^2\right).
\end{aligned}
\]
For a list $I$ of mode indices, with repetitions allowed, the normal-ordered product $W_I={:}\prod_{i\in I}\chi_i{:}$ creates one quantum for each entry in $I$. Thus
\[
 \mathcal L W_I=E_I W_I,\qquad
 E_I=\sum_{i\in I}\Omega_i,\qquad \Omega_i=A_i\alpha_i .
\]
For $I\ne\varnothing$, Eq.~\eqref{eq:full} gives $\mathcal R W_I=W_I/E_I$. Since $\mathcal R1=0$, we have
\[
 \mathcal R\mathcal L f=\mathcal L\mathcal R f=f-\avg{f}_0 ,
\]
where $\avg{\cdot}_0$ is the free-vacuum average on $\Sigma$.

\hypertarget{end:add}{}\para{Perturbation theory}
Write the interacting vacuum as $\Phi=\e^{-U}\Phi_{\rm free}$. We normal order the interaction $\mathcal V$ in the free vacuum on $\Sigma$ and subtract the resulting constant and $E_{0,\rm free}$ from $H$ (Supplemental Material, Sec.~\hyperlink{sm:band}{S1}). The product rule gives
\begin{equation}\label{eq:localenergy}
 \frac{H\Phi}{\Phi}=\mathcal V-\mathcal L U
                 -\frac12\sum_i A_i(\partial_i U)^2 .
\end{equation}
For an eigenstate the left side is constant, so applying $\mathcal R$ eliminates the unknown energy. We fix the additive constant in $U$ by setting $\avg{U}_0=0$.

We restrict the modes to $L$ and multiply $\mathcal V_L=v_2 V_2+v_4 V_4$ by a parameter $\lambda$. Here $v_2=r_\Sigma/2$ and $v_4=g/4!$, with $r_\Sigma$ the shifted mass coefficient in Eq.~\eqref{eq:wickshift}. We obtain
\begin{equation}\label{eq:polynomials}
\begin{aligned}
 U&=\lambda\mathcal R\mathcal V_L+\mathcal W[U],\\
 \mathcal W[U]&=-\tfrac12\mathcal R\sum_{j\in L}A_j(\partial_j U)^2 .
\end{aligned}
\end{equation}
Substituting $U=\lambda U^{(1)}+\lambda^2 U^{(2)}+\cdots$ gives
\begin{equation}\label{eq:orders}
\begin{aligned}
 U^{(1)}&=\mathcal R\mathcal V_L
 =\sum_{d=2,4}\sum_{I\in L^d}\frac{v_d}{E_I}
 \Bigl(\int_\Sigma\!\dd A\,\prod_{i\in I}Y_i\Bigr)W_I,\\
 U^{(2)}&=\mathcal W[U^{(1)}].
\end{aligned}
\end{equation}
\hypertarget{end:first}{}The quartic part of $U^{(1)}$ is
\begin{equation}
 U_4(L)=\frac{g}{4!}\sum_{i,j,k,l\in L}
 \frac{\int_\Sigma\!\dd A\,Y_iY_jY_kY_l}
 {\Omega_i+\Omega_j+\Omega_k+\Omega_l}
 {:}\chi_i\chi_j\chi_k\chi_l{:}.
 \label{eq:first}
\end{equation}

\para{Variational basis}
Squaring the linear and cubic terms in $\partial_j U^{(1)}$ gives degrees $d=2,4,6$ once $\mathcal R$ removes the constant. For each degree we replace the first-order weight in Eq.~\eqref{eq:orders} by a polynomial,
\[
 \frac{v_d}{E_I}\ \longrightarrow\
 \sum_{k=1}^{K_0} b_{dk}\left(\frac{d\mu}{E_I}\right)^k,
 \qquad |I|=d ,
\]
with $v_6=0$ at first order. Since $(d\mu\mathcal R)^k W_I=(d\mu/E_I)^k W_I$, summing over $I$ and $d$ gives Eq.~\eqref{eq:expansion}.

In analogy with $U^{(2)}=\mathcal W[U^{(1)}]$ in Eq.~\eqref{eq:orders}, we apply $\mathcal W$ to the optimized polynomial $U_{*,0}$ from Eq.~\eqref{eq:expansion}. We hold this additional basis function fixed and optimize its amplitude $c$ jointly with the twelve coefficients $b_{dk}$ in Eq.~\eqref{eq:corrected}. This correction adds terms through degree ten and preserves the spatial symmetries and $\mathbb Z_2$ parity.

More generally, at step $n$ we optimize $U_{\theta,n}$ to obtain $U_{*,n}$ and set
\[
 U_{\theta,n+1}=U_{\theta,n}+c_{n+1}\,\mathcal W[U_{*,n}].
\]
Setting $c_{n+1}=0$ recovers the previous family. We use one such step for Fig.~\ref{fig:spectra} and Table~\ref{tab:scalars}. The recursion acts on the polynomial before the large-field modification of Sec.~\hyperlink{sm:guard}{S1}. In evaluating the state and its derivatives we include this modification in $U_\theta$.

\section*{B. Bounding the vacuum fidelity}

\hypertarget{end:fidelity}{}\noindent\textit{Why can the energy variance give a loose bound?}\,---Let $\ket{\nu}$ be the energy eigenstates in the symmetry sector of the optimized vacuum $\ket{\psi_\theta}$, ordered by energy. For a reference energy $E_*$, write $D_H=H-E_*$ and $x_\nu=E_\nu-E_*$. Suppose $x_1\ge\gamma>0$. Since the residual $\ket r=D_H\ket{\psi_\theta}$ has components $\langle\nu|r\rangle=x_\nu\langle\nu|\psi_\theta\rangle$, the fidelity $F_0=|\langle0|\psi_\theta\rangle|^2$ satisfies
\begin{equation}\label{eq:infidelity}
 1-F_0=\sum_{\nu>0}\frac{|\langle\nu|r\rangle|^2}{x_\nu^2}
 \le\frac{\|r\|^2}{\gamma^2}.
\end{equation}
For $E_*=\avg{H}_{\psi_\theta}$, $\|r\|^2$ is the energy variance. An excitation of probability $p$ and shifted energy $x$ contributes $p$ to $1-F_0$ but $p(x/\gamma)^2$ to the upper bound. Since the spectrum of the regulated Hamiltonian is unbounded above, even a small admixture of a high-energy state can produce a large variance.

To suppress high energies we use a decaying exponential, accessible by Euclidean time evolution. For $t>0$ we match $b_0\e^{-tx}$ to $x^{-2}$ at $x=\gamma$ and add the smallest constant $a$ that makes the bound valid for all $x\ge\gamma$,
\[
 b_0=\frac{\e^{t\gamma}}{\gamma^2},\qquad
 a=\sup_{x\ge\gamma}\left(x^{-2}-b_0\e^{-tx}\right).
\]
Inserting $x^{-2}\le a+b_0\e^{-tx}$ into Eq.~\eqref{eq:infidelity} and including the nonnegative vacuum contribution on the right gives Eq.~\eqref{eq:loss},
\[
 1-F_0\le a\|r\|^2+b_0\bra r\e^{-tD_H}\ket r .
\]

\hypertarget{end:trace}{}\para{Obtaining the lower bound $\gamma$}
We isolate the excited-state contribution to the symmetry-resolved partition function
\[
 Z(\tau)=\operatorname{Tr}_{\rm sec}\e^{-\tau D_H}
 =\sum_{\nu\ge0}\e^{-\tau x_\nu},\qquad \tau>0 .
\]
Let $e$ be the mean of $D_H$ in a normalized trial state in this sector. Given upper bounds $Z_U\ge Z(\tau)$ and $e_U\ge e$, the variational principle gives $x_0\le e\le e_U$. The vacuum therefore contributes at least $\e^{-\tau e_U}$, leaving
\begin{equation}\label{eq:tracegap}
 \e^{-\tau x_1}\le Z(\tau)-\e^{-\tau x_0}
 \le Z_U-\e^{-\tau e_U}.
\end{equation}
Taking the logarithm gives Eq.~\eqref{eq:threshold},
\[
 x_1\ge\gamma=-\tau^{-1}\log\!\left[Z_U-\e^{-\tau e_U}\right].
\]
The threshold is positive when the bracket is less than one.

\hypertarget{end:residual}{}\noindent\textit{How do we evaluate the bound in the continuum?}\,---For paths $\phi(s)$ from $\varphi$ to $\varphi'$ in time $t>0$, set
\[
 \begin{aligned}
 S_0[\phi]&=\int_0^t\!\dd s\sum_i\left[
 \frac{\dot\phi_i^2+\Omega_i^2\phi_i^2}{2A_i}-\frac{\Omega_i}{2}\right],\\
 I_t[\phi]&=\int_0^t\!\dd s\,[\mathcal V(\phi(s))-E_*].
 \end{aligned}
\]
The free and interacting kernels are~\cite{simonFKN}
\[
 \begin{aligned}
 \bra{\varphi'}\e^{-t(H_0-E_{0,\rm free})}\ket{\varphi}
 &=\int_{\varphi}^{\varphi'}\!\mathcal D\phi\,\e^{-S_0},\\
 \bra{\varphi'}\e^{-tD_H}\ket{\varphi}
 &=\int_{\varphi}^{\varphi'}\!\mathcal D\phi\,\e^{-S_0-I_t}.
 \end{aligned}
\]

At fixed endpoints, the ratio of the interacting kernel to the free kernel is the free average of $\e^{-I_t}$.

For a symmetry $h$, let $Z_{0,h}$ and $\mathbb E_{0,h}$ denote the free partition function and average with $\varphi'=h\varphi$. The group average projects onto the vacuum sector~\cite{dellaMorteTrace},
\[
 Z(\tau)=\int\dd h\,Z_{0,h}(\tau)\,\mathbb E_{0,h}[\e^{-I_\tau}].
\]

For Eq.~\eqref{eq:loss}, let $Z_0^{\rm op}(t;X)$ be the free path integral with insertion $X$ and $\Phi_{\rm free}$ at both ends, so $Z_0^{\rm op}(t;1)=1$. With $r=f\Phi_{\rm free}$ and $f(s)=f(\phi(s))$,
\[
 \begin{aligned}
 \|r\|^2 &= Z_0^{\rm op}(0;|f|^2)=\avg{|f|^2}_0,\\
 \bra r\e^{-tD_H}\ket r &= Z_0^{\rm op}(t;f^*(t)f(0)\e^{-I_t}).
 \end{aligned}
\]
At $t=0$ we average over one field drawn from $|\Phi_{\rm free}|^2$.

\para{Separating low and high modes}
Sampling these path integrals gives both terms in Eq.~\eqref{eq:loss}. An excitation of probability $p$ contributes $a p x_\nu^2$ to the first term even when $t x_\nu\gg1$.
To obtain a tighter bound, we consider another state $\ket{\widetilde\psi_\theta}$, which differs from $\ket{\psi_\theta}$ only in the high modes. We put these modes in their free vacuum, $\langle\phi|\widetilde\psi_\theta\rangle \propto \e^{-U_\theta(\phi^{<})}\Phi_{\rm free}(\phi)$. The low-mode probability distribution $P_\theta$ remains unchanged. The trace distance $\delta_\theta$ between the two states follows directly from the overlap of their high-mode Gaussians (Sec.~\hyperref[sm:sec4]{S4}).

The advantage of this choice is that only the interaction $\mathcal V$ can excite the high modes. As in Eq.~\eqref{eq:probability}, we average over the high modes at fixed $\phi^{<}$,
\[
 R_L(\phi^{<})=
 \mathbb E_{\phi^{>}}\!\left[
 \frac{\bra{\phi}D_H\ket{\widetilde\psi_\theta}}
 {\langle\phi|\widetilde\psi_\theta\rangle}
 \right],
\]
where the $\phi_i$ for $i\notin L$ are independent Gaussians with mean zero and variance $1/(2\alpha_i)$. We also use $R_L$ to denote the corresponding multiplication operator on the full Hilbert space,
\[
 (R_L\Phi)(\phi)=R_L(\phi^{<})\Phi(\phi).
\]
Writing $\overline{\mathcal V}=\mathbb E_{\phi^{>}}[\mathcal V]$, Eq.~\eqref{eq:localenergy} gives
\[
 D_H\ket{\widetilde\psi_\theta}
 = R_L\ket{\widetilde\psi_\theta}
 +(\mathcal V-\overline{\mathcal V})\ket{\widetilde\psi_\theta}.
\]
The first term leaves the high modes in their vacuum. The second excites at least one high mode.
Projecting onto $\bra\nu$ and dividing by $x_\nu$ gives the two contributions to each excited-state amplitude $\langle\nu|\widetilde\psi_\theta\rangle$.
For the first contribution, the argument leading to Eq.~\eqref{eq:loss} bounds its squared norm by $aC(0)+b_0 C(t)$, where
\begin{equation}\label{eq:lowcorr}
 C(t)=\bra{\widetilde\psi_\theta}R_L\e^{-tD_H}R_L\ket{\widetilde\psi_\theta}.
\end{equation}
We estimate $e$ and $C(0)$ by sampling $P_\theta$, and $C(t)$ for $t>0$ by sampling Euclidean paths. Section~\hyperref[sm:sec4]{S4} describes the sampling procedure and derives a bound on the norm $\delta_{\rm high}$ of the second contribution.

Combining the two contributions and accounting for the change of Gaussian, the triangle inequality gives
\begin{equation}\label{eq:resbound}
 \sqrt{1-F_0}\le\sqrt{aC(0)+b_0 C(t)}+\delta_{\rm high}+\delta_\theta .
\end{equation}

\para{Statistical estimates}
On the sphere, Table~\ref{tab:fid} gives
\[
 \sqrt{1-F_0}\lesssim
 \underbrace{0.027683}_{\text{low}}
 +\underbrace{0.001327}_{\text{high}}
 +\underbrace{1.66\times10^{-14}}_{\text{Gaussian}} .
\]
Squaring gives $F_0\gtrsim 0.999158$.

\onecolumngrid
\clearpage
\setcounter{equation}{0}
\setcounter{table}{0}
\renewcommand{\theequation}{S\arabic{equation}}
\renewcommand{\thetable}{S\Roman{table}}
\renewcommand{\theHequation}{supp.\arabic{equation}}
\renewcommand{\theHtable}{supp.\arabic{table}}

\pdfbookmark[0]{Supplemental Material}{ctns-supplement}
\begin{center}
  {\large\bfseries Supplemental Material for \textit{\ctnsTitle}\par}
  \medskip
  \ctnsAuthor
\end{center}

\section*{S1. Ultraviolet completion and zero-width limit}\label{sm:sec1}

\hypertarget{sm:quadrature}{}\para{Gaussian auxiliary fields}
Let $L$ be the set of low modes and $A_i=1+q_i/\Lambda^2$. For $i\notin L$ we approximate the free coefficient $\alpha_i=\sqrt{(q_i+\mu^2)/A_i}$ by $\beta_i=\Lambda-D_i$ with $D_i=\sum_a w_a/(q_i+p_a)$ [Eq.~\eqref{eq:gaussian}]. To choose $w_a$ and $p_a$ for $\Lambda>\mu$, we use
\begin{equation}\label{eq:stieltjes}
 \Lambda-\alpha_i=\frac{\Lambda}{\pi}
 \int_{\mu^2}^{\Lambda^2}\frac{\dd p}{q_i+p}
 \sqrt{\frac{p-\mu^2}{\Lambda^2-p}} .
\end{equation}
Setting $p=\mu^2+(\Lambda^2-\mu^2)(1+x)/2$ gives the Jacobi weight $\sqrt{(1+x)/(1-x)}$ on $[-1,1]$. The three-point rule gives
\begin{equation}\label{sm:eq:quad}
 x_a=\cos\frac{(2a-1)\pi}{7},\qquad
 p_a=\mu^2+(\Lambda^2-\mu^2)\frac{1+x_a}{2},\qquad
 w_a=\frac{2\Lambda}{7}(p_a-\mu^2),\qquad a=1,2,3 .
\end{equation}
The coefficient of $q_i^{-k-1}$ in the expansion of $(q_i+p)^{-1}$ is $(-p)^k$. The rule integrates these coefficients exactly for $k=0,\ldots,5$, so $\beta_i-\alpha_i=O(q_i^{-7})$.

The $1/q_i$ term controls convergence of the energy. A Gaussian with coefficient $\beta_i$ has $\avg{\phi_i^2}=1/(2\beta_i)$ and $\avg{\pi_i^2}=\beta_i/2$. With $\Omega_i=A_i\alpha_i$, its excess energy in Eq.~\eqref{eq:regulator} is
\[
 \avg{H_{0,i}}-\frac{\Omega_i}{2}
 =\frac{A_i}{4}\left(\beta_i+\frac{\alpha_i^2}{\beta_i}-2\alpha_i\right)
 =\frac{A_i(\beta_i-\alpha_i)^2}{4\beta_i}.
\]
A mismatch at order $1/q_i$ gives an excess energy proportional to $1/q_i$. In two dimensions the mean density of modes per unit $q$ tends to a constant, so the sum diverges logarithmically. Matching this coefficient reduces the excess energy per mode to $O(q_i^{-3})$ or smaller and the sum converges [Fig.~\ref{fig:tail}(b)].

\hypertarget{sm:band}{}\para{Normal ordering}
Equation~\eqref{eq:ham} uses planar normal ordering on both geometries. Let $C_\Sigma=\avg{\chi^2}_{0,\Sigma}$ and $C_\infty=\avg{\chi^2}_{0,\mathbb R^2}$ be the free vacuum variances at a point. Changing the normal ordering to the free vacuum on $\Sigma$ gives
\[
 {:}\chi^4{:}_{\mathbb R^2}={:}\chi^4{:}_\Sigma+6(C_\Sigma-C_\infty){:}\chi^2{:}_\Sigma+3(C_\Sigma-C_\infty)^2 .
\]
Since \({:}\chi^2{:}_{\mathbb R^2}={:}\chi^2{:}_\Sigma+C_\Sigma-C_\infty\), the coefficient of \({:}\chi^2{:}_\Sigma/2\) becomes
\begin{equation}\label{eq:wickshift}
 r_\Sigma=m_\Sigma+\tfrac g2(C_\Sigma-C_\infty).
\end{equation}
We subtract the constant and $E_{0,\rm free}$ from $H$. The interaction $\mathcal V$ in End Matter~\hyperlink{end:add}{A} is then $\int_\Sigma\dd A\, [r_\Sigma{:}\chi^2{:}_\Sigma/2+g{:}\chi^4{:}_\Sigma/4!]$.

\hypertarget{sm:limit}{}\para{Zero-width limit}
To impose $\xi_i=\phi_i$ for $i\in L$, we couple an auxiliary field $\xi$ to the low modes by a Gaussian of width $\eta$. With $S_{\rm G}$ and $j_{i,\rm G}$ the Gaussian action and source in Eq.~\eqref{eq:state}, we take
\begin{equation}\label{eq:width}
 S_\eta=S_{\rm G}+\tfrac12\sum_{i\in L}(\alpha_i+\eta^{-2})\xi_i^2+U_\theta(\xi),\qquad
 j_i=j_{i,\rm G}+\eta^{-2}\xi_i,\qquad B_i=D_i+\eta^{-2}\quad(i\in L).
\end{equation}
Integrating out the Gaussian fields $u$ leaves $B_i-D_i=\eta^{-2}$ on $L$. The terms proportional to $\eta^{-2}$ combine into $-|\xi-\phi^{<}|^2/(2\eta^2)$ in the exponent. With $G_\eta$ the normalized Gaussian of covariance $\eta^2\mathbf 1$, the low-mode factor is the convolution of $G_\eta$ with $g_\theta$ of Eq.~\eqref{eq:g},
\[
 g_{\theta,\eta}(\phi^{<})=\int\!\dd^{|L|}\xi\,G_\eta(\phi^{<}-\xi)\,g_\theta(\xi)
 \ \xrightarrow{\ \eta\to0^+\ }\ g_\theta(\phi^{<})
\]
in $L^2$ for any square-integrable $g_\theta$. The bra and ket now share the same low field, giving the sampling density $P_\theta\propto |g_\theta|^2$ even for complex $g_\theta$.

\hypertarget{sm:guard}{}\para{Normalizability at large fields}
The polynomial in Eq.~\eqref{eq:corrected} can tend to $-\infty$ along some field directions. To ensure decay in every direction we use the first-order quartic in Eq.~\eqref{eq:first}. Inserting $1/E_I=\int_0^\infty\dd s\,\e^{-sE_I}$ gives
\begin{equation}\label{eq:laplace}
 U_4(L)=\frac{g}{4!}\int_0^\infty\!\dd s\int_\Sigma\!\dd A\,{:}\chi_s^4{:},
 \qquad \chi_s=\sum_{i\in L}\e^{-s\Omega_i}\chi_iY_i .
\end{equation}
Normal ordering uses the free variance of $\chi_s$ and changes only the quadratic and constant terms. For $g>0$ the quartic term is positive in every nonzero field direction.

Let $y=U_\theta-U_4(L)$ for the real polynomial $U_\theta$ in Eq.~\eqref{eq:corrected}. In the wave functional~\eqref{eq:g} we replace
\[
 \e^{-U_\theta}\ \longrightarrow\ \e^{-U_\theta}\frac{\e^y}{T_{48}(y)}=\frac{\e^{-U_4(L)}}{T_{48}(y)},
 \qquad T_{48}(y)=\sum_{k=0}^{48}\frac{y^k}{k!}.
\]
The factor $\e^y/T_{48}(y)$ differs from one at order $y^{49}$ near zero. For $y\ge0$, $T_{48}(y)\ge1$. For $y<0$, Taylor's theorem gives $T_{48}(y)>\e^y$. Thus $T_{48}$ is positive and grows at both ends of the real axis. Its reciprocal is bounded, so the quartic ensures square integrability. When evaluating this state and its derivatives below, we use $U_4(L)+\log T_{48}(y)$ for the full exponent $U_\theta$.

\section*{S2. Mass calibration and conformal data}\label{sm:sec2}

\para{Sphere spectrum and scalar observables}
At $R=3$, $m_{\sph}=0.235$ and $K=13$, we use the same $24\,576$ fields for Fig.~\ref{fig:spectra}(a) and Table~\ref{tab:scalars}. Table~\ref{sm:tab:spectrum} compares all 38 multiplets with CFT dimensions~\cite{bootstrap,lauchli,lightcone} at fixed spin and $\mathbb Z_2$ parity.

We use the mass derivative $\partial_m H$, with $m=m_\Sigma$, for both the squared-field insertion in Eq.~\eqref{eq:ope} and the mass calibration below. Since $Y_{00}=1/\sqrt{|\Sigma|}$, Eq.~\eqref{eq:ham} gives $(\chi^2)_{00}=2\,\partial_m H/\sqrt{|\Sigma|}$ up to a multiple of the identity. The identity drops out of the diagonal difference and the off-diagonal matrix element. The common factor cancels in the ratio.

\para{Mass calibration}
For Fig.~\ref{fig:spectra}(b) we use $K=17$ and determine $m_\sigma(R)$ separately at each radius. We choose a variational subspace at $m_0$ and hold it fixed as we vary $m$. Since $H$ is linear in $m$, the overlap matrix $S$ and the matrices of $H(m_0)$ and $\partial_m H$ suffice. We solve
\begin{equation}\label{sm:eq:mass}
 \big[H(m_0)+(m-m_0)\partial_m H\big]v_a(m)=E_a(m)S v_a(m)
\end{equation}
and find the mass at which $3(E_{\partial\sigma}-E_\sigma)/(E_T-E_0)=1$. We use $m_0=0.2188+0.147/R^2$ except at $R=3$, where $m_0=0.235$. We retain three even scalars, including the vacuum, and two states in each of the odd scalar, odd vector and even spin-two sectors. The angular cutoff $\ell_{\max}$, number of measurement fields $N$ and resulting mass are
\[
\begin{array}{c@{\quad}r@{\quad}r@{\quad}c}
 R & \ell_{\max} & N & m_\sigma(R) \\ \hline
 2   &24 & 65\,536 &0.25471(48)\\
 2.5 &30 & 65\,536 &0.24129(49)\\
 3   &72 & 65\,536 &0.23405(60)\\
 3.5 &42 & 65\,536 &0.22904(63)\\
 4   &72 &131\,072 &0.22683(53)
\end{array}
\]
At each radius we omit one block of 512 fields at a time in all sectors together and solve the spacing condition again. We fit the five masses in Eq.~\eqref{eq:mass} with weights given by their inverse jackknife variances. For the design matrix with rows $X_i=(1,R_i^{-2})$ and diagonal weight matrix $W$, the covariance of $(m_\infty,c)$ is $C=(X^T W X)^{-1}$. The band in Fig.~\ref{fig:spectra}(b) has half-width $\sqrt{x C x^T}$ at $x=(1,R^{-2})$.

\para{Square torus}
For Fig.~\ref{fig:spectra}(c) and Table~\ref{sm:tab:torus} we use the unrounded intercept $m_\infty\simeq0.21726925$ at $R=2$ and $K=17$. We retain eight states per sector, including the vacuum in the even sector at zero momentum. We divide every gap by $G_-$, the lowest odd gap at zero momentum. To preserve correlations from this common denominator, we rediagonalize all sectors together in each jackknife sample at fixed $m_\infty$. We separately vary the mass by one standard error in either direction and solve Eq.~\eqref{sm:eq:mass} in the same subspaces. The last column of Table~\ref{sm:tab:torus} gives half the difference between the two ratios.

\para{Lattice comparison}
For all 25 levels we divide the square-lattice gaps in Supplemental Table II of Ref.~\cite{schuler} by the lowest odd gap. This gives $4.71/1.28$ and $8.77/1.28$ for $G_+/G_-$ and $G_{-,2}/G_-$ at zero momentum. Both numerators rely on exact diagonalization of up to 40 spins followed by extrapolation in the inverse number of sites. The denominator also uses quantum Monte Carlo data.

To assess the sensitivity to the lattice discretization we use the ratios reported directly in Fig.~2 of Ref.~\cite{schuler}, since the tabulated gaps are rounded. At the same torus shape $\tau=i$, the square and square-octagon lattices give $(3.69,6.87)$ and $(3.78,7.01)$, respectively. The square-octagon estimates exceed the square-lattice estimates by $2.4\%$ and $2.0\%$, respectively.

\clearpage
\pdfbookmark[1]{Table SI. Sphere spectrum}{tab-sphere}
\begin{table*}[t]
\caption{Sphere spectrum in Fig.~\ref{fig:spectra}(a) at $R=3$, $m_{\mathbb S^2}=0.235$, $g=58$ and $K=13$.
The signed deviations $\delta_a=100(d_a/\Delta_{\rm CFT}-1)$ use unrounded gaps $d_a=3G_a/G_T$. We use the same $24\,576$ fields and vacuum as in Table~\ref{tab:scalars}.
The column \emph{Level} gives the number of descendant steps from the primary. For nearby levels the assignments refer to energy rank at fixed spin $J$ and $\mathbb Z_2$ parity. All states have spatial parity $(-1)^J$. Parentheses give one sampling standard error in the last digits.}
\label{sm:tab:spectrum}
\begin{ruledtabular}
\begin{tabular}{cccrrr}
$J$ & Primary & Level & $\Delta_{\rm CFT}$ & $d_a$ & $\delta_a$ (\%)\\
\hline\multicolumn{6}{c}{$\mathbb Z_2$-odd multiplets}\\\hline
$0$ & $\sigma$ & $0$ & $0.518149$ & $0.5153(17)$ & $-0.54$\\
$0$ & $\sigma$ & $2$ & $2.518149$ & $2.5037(85)$ & $-0.57$\\
$0$ & $\sigma$ & $4$ & $4.518149$ & $4.5122(73)$ & $-0.13$\\
$0$ & $\sigma'$ & $0$ & $5.290600$ & $5.3013(235)$ & $+0.20$\\
$1$ & $\sigma$ & $1$ & $1.518149$ & $1.5081(16)$ & $-0.66$\\
$1$ & $\sigma$ & $3$ & $3.518149$ & $3.5231(75)$ & $+0.14$\\
$1$ & $\sigma_2$ & $1$ & $5.180305$ & $5.1990(110)$ & $+0.36$\\
$1$ & $\sigma$ & $5$ & $5.518149$ & $5.5566(87)$ & $+0.70$\\
$2$ & $\sigma$ & $2$ & $2.518149$ & $2.5270(28)$ & $+0.35$\\
$2$ & $\sigma_2$ & $0$ & $4.180305$ & $4.1970(50)$ & $+0.40$\\
$2$ & $\sigma$ & $4$ & $4.518149$ & $4.5309(61)$ & $+0.28$\\
$2$ & $\sigma_3$ & $1$ & $5.638040$ & $5.6845(75)$ & $+0.82$\\
$3$ & $\sigma$ & $3$ & $3.518149$ & $3.5935(46)$ & $+2.14$\\
$3$ & $\sigma_3$ & $0$ & $4.638040$ & $4.6523(56)$ & $+0.31$\\
$3$ & $\sigma_2$ & $1$ & $5.180305$ & $5.2471(74)$ & $+1.29$\\
$3$ & $\sigma$ & $5$ & $5.518149$ & $5.5710(82)$ & $+0.96$\\
$4$ & $\sigma$ & $4$ & $4.518149$ & $4.7088(56)$ & $+4.22$\\
$4$ & $\sigma_3$ & $1$ & $5.638040$ & $5.7001(61)$ & $+1.10$\\
$5$ & $\sigma$ & $5$ & $5.518149$ & $5.9110(69)$ & $+7.12$\\
\hline\multicolumn{6}{c}{$\mathbb Z_2$-even multiplets}\\\hline
$0$ & $\epsilon$ & $0$ & $1.412625$ & $1.4059(51)$ & $-0.47$\\
$0$ & $\epsilon$ & $2$ & $3.412625$ & $3.4052(67)$ & $-0.22$\\
$0$ & $\epsilon'$ & $0$ & $3.829510$ & $3.8291(153)$ & $-0.01$\\
$0$ & $\epsilon$ & $4$ & $5.412625$ & $5.4707(118)$ & $+1.07$\\
$0$ & $\epsilon'$ & $2$ & $5.829510$ & $5.8954(168)$ & $+1.13$\\
$1$ & $\epsilon$ & $1$ & $2.412625$ & $2.4106(35)$ & $-0.08$\\
$1$ & $\epsilon$ & $3$ & $4.412625$ & $4.4198(47)$ & $+0.16$\\
$1$ & $\epsilon'$ & $1$ & $4.829510$ & $4.8387(131)$ & $+0.19$\\
$2$ & $T$ & $0$ & $3.000000$ & $3$ & $0.00$\\
$2$ & $\epsilon$ & $2$ & $3.412625$ & $3.4248(42)$ & $+0.36$\\
$2$ & $T$ & $2$ & $5.000000$ & $5.0667(58)$ & $+1.33$\\
$2$ & $\epsilon$ & $4$ & $5.412625$ & $5.4714(73)$ & $+1.09$\\
$2$ & $T'$ & $0$ & $5.509150$ & $5.5679(108)$ & $+1.07$\\
$2$ & $\epsilon'$ & $2$ & $5.829510$ & $5.8868(106)$ & $+0.98$\\
$3$ & $T$ & $1$ & $4.000000$ & $4.0372(40)$ & $+0.93$\\
$3$ & $\epsilon$ & $3$ & $4.412625$ & $4.4603(48)$ & $+1.08$\\
$4$ & $T$ & $2$ & $5.000000$ & $5.0827(64)$ & $+1.65$\\
$4$ & $C$ & $0$ & $5.022665$ & $5.1303(64)$ & $+2.14$\\
$4$ & $\epsilon$ & $4$ & $5.412625$ & $5.5499(73)$ & $+2.54$\\
\end{tabular}
\end{ruledtabular}
\end{table*}

\clearpage
\pdfbookmark[1]{Table SII. Torus spectrum}{tab-torus}
\begin{table*}[t]
\caption{Square-torus spectrum in Fig.~\ref{fig:spectra}(c) at $R=2$, $m_{\tor}=m_\infty$, $g=58$ and $K=17$.
We order the excited states by energy at fixed momentum $2\pi\mathbf n/b$ and $\mathbb Z_2$ parity. The rank in the even sector at $\mathbf n=0$ excludes the vacuum.
For both calculations we divide each gap by the lowest odd gap at zero momentum, giving $g_a=G_a/G_-$. The lattice column uses Supplemental Table II of Ref.~\cite{schuler}.
The signed deviations $\delta_a=100(g_a/g_a^{\rm lat}-1)$ use ratios before rounding. Parentheses give one sampling standard error from $65\,536$ fields at fixed mass. The last column gives the signed half-difference $\delta_m g_a=[g_a(m_\infty+\sigma_m)-g_a(m_\infty-\sigma_m)]/2$ for $\sigma_m=\operatorname{SE}(m_\infty)$. The mass shift is common to all levels.}
\label{sm:tab:torus}
\begin{ruledtabular}
\begin{tabular}{cccrrrr}
$\mathbf n$ & Parity & Rank & $g_a$ & $g_a^{\rm lat}$ & $\delta_a$ (\%) & $\delta_m g_a$\\
\hline
$(0,0)$ & $-$ & $1$ & $1$ & $1$ & $0.00$ & $0$\\
$(0,0)$ & $-$ & $2$ & $6.682(6)$ & $6.852$ & $-2.47$ & $-0.0094$\\
$(0,0)$ & $-$ & $3$ & $13.929(13)$ & $13.828$ & $+0.73$ & $-0.0245$\\
$(0,0)$ & $+$ & $1$ & $3.6265(32)$ & $3.680$ & $-1.45$ & $-0.0048$\\
$(0,0)$ & $+$ & $2$ & $10.279(10)$ & $10.078$ & $+2.00$ & $-0.0154$\\
$(0,0)$ & $+$ & $3$ & $10.629(11)$ & $11.016$ & $-3.51$ & $-0.0196$\\
$(0,0)$ & $+$ & $4$ & $11.955(11)$ & $11.250$ & $+6.26$ & $-0.0223$\\
$(0,0)$ & $+$ & $5$ & $15.309(13)$ & $13.984$ & $+9.47$ & $-0.0289$\\
\hline
$(1,0)$ & $-$ & $1$ & $5.4711(46)$ & $5.305$ & $+3.14$ & $-0.0105$\\
$(1,0)$ & $-$ & $2$ & $10.5066(97)$ & $10.625$ & $-1.11$ & $-0.0172$\\
$(1,0)$ & $+$ & $1$ & $7.5267(61)$ & $7.437$ & $+1.20$ & $-0.0126$\\
$(1,0)$ & $+$ & $2$ & $13.021(11)$ & $12.500$ & $+4.17$ & $-0.0244$\\
$(1,0)$ & $+$ & $3$ & $13.749(12)$ & $13.516$ & $+1.73$ & $-0.0246$\\
\hline
$(1,1)$ & $-$ & $1$ & $7.7643(62)$ & $7.375$ & $+5.28$ & $-0.0149$\\
$(1,1)$ & $-$ & $2$ & $12.331(10)$ & $12.188$ & $+1.18$ & $-0.0210$\\
$(1,1)$ & $-$ & $3$ & $14.229(12)$ & $14.375$ & $-1.02$ & $-0.0249$\\
$(1,1)$ & $+$ & $1$ & $9.3533(77)$ & $9.062$ & $+3.21$ & $-0.0161$\\
$(1,1)$ & $+$ & $2$ & $11.4232(96)$ & $11.328$ & $+0.84$ & $-0.0211$\\
\hline
$(2,0)$ & $-$ & $1$ & $11.2567(89)$ & $10.273$ & $+9.57$ & $-0.0214$\\
$(2,0)$ & $-$ & $2$ & $13.895(12)$ & $13.750$ & $+1.05$ & $-0.0245$\\
$(2,0)$ & $+$ & $1$ & $10.8034(99)$ & $10.547$ & $+2.43$ & $-0.0199$\\
$(2,0)$ & $+$ & $2$ & $12.849(10)$ & $11.641$ & $+10.38$ & $-0.0227$\\
\hline
$(2,1)$ & $-$ & $1$ & $12.798(10)$ & $11.461$ & $+11.66$ & $-0.0244$\\
$(2,1)$ & $+$ & $1$ & $13.134(11)$ & $12.031$ & $+9.17$ & $-0.0243$\\
\hline
$(2,2)$ & $-$ & $1$ & $16.943(13)$ & $14.422$ & $+17.48$ & $-0.0320$\\
\end{tabular}
\end{ruledtabular}
\end{table*}

\begin{table*}[t]
\caption{Settings for the sphere and torus spectra in Figs.~\ref{fig:spectra}(a) and \ref{fig:spectra}(c). The cutoff is $\ell_{\max}$ on the sphere and $\max(|n_x|,|n_y|)$ on the torus. We fit the vacuum and select the excitation subspaces on one set of fields and measure the spectra on another. Section~\hyperref[sm:sec3]{S3} describes the exponential approximation and the sampling procedure.}\label{sm:tab:settings}
\begin{ruledtabular}
\begin{tabular}{lcc}
 & Sphere, $R=3$ & Torus, $R=2$\\\hline
$m_\Sigma$, $r_\Sigma$ & $0.235,\ 0.3251508$ & $0.21726925,\ 0.2634393$\\
Cutoff and number $|L|$ of real modes & $72,\ 5329$ & $24,\ 2401$\\
Exponential nodes for $U_{\theta,0}$, $\mathcal W[U_{*,0}]$ & $36,\ 20$ & $36,\ 18$\\
Maximum excitation grade $K$ & $13$ & $17$\\
Fields for optimization and state selection & $12\,288$ & $12\,288$\\
Spectral measurement fields & $24\,576$ & $65\,536$\\
\end{tabular}
\end{ruledtabular}
\end{table*}

\clearpage
\section*{S3. Monte Carlo contraction and spectroscopy}\label{sm:sec3}

We need independent fields and weights for Eq.~\eqref{eq:probability}. We first describe Hamiltonian Monte Carlo and then show how to use the same dynamics for importance sampling. This lets us use a simple force during the trajectory and evaluate the full wave functional only at the endpoint.

\hypertarget{sm:hmc}{}\subsection*{Hamiltonian Monte Carlo and importance sampling}

\hypertarget{sm:sampling}{}\para{Hamiltonian Monte Carlo}
Suppose we wish to sample configurations $x$ from a density $p(x)$ known up to a constant. Hamiltonian Monte Carlo (HMC)~\cite{hmc} treats $V(x)=-\log p(x)$ as a potential energy. We introduce a fictitious momentum $v$ with an even kinetic energy $T(v)$ and density $\mu(v)\propto\e^{-T(v)}$. The pair $y=(x,v)$ evolves in fictitious time $t$ according to
\begin{equation}\label{eq:hmc}
 \mathcal H(y)=V(x)+T(v),\qquad
 \frac{\dd x}{\dd t}=\nabla_v T(v),\qquad
 \frac{\dd v}{\dd t}=-\nabla_x V(x).
\end{equation}
Exact Hamiltonian evolution conserves energy and preserves volume. It therefore preserves the joint density $p(x)\mu(v)\propto\e^{-\mathcal H(y)}$. Integrating out $v$ recovers $p(x)$.

Starting from the current $x$, we draw a fresh $v$ from $\mu(v)$ and integrate Eq.~\eqref{eq:hmc} for a time $t_{\rm f}$ with a reversible, volume-preserving scheme. Reversing the final momentum gives the proposal $y'=(x',v')$. Applying the same map to $y'$ retraces the trajectory and returns $y$. We accept $x'$ with probability
\[
 \min\!\left\{1,\e^{\mathcal H(y)-\mathcal H(y')}\right\}
\]
and otherwise keep $x$. This Metropolis step corrects for integration errors and ensures detailed balance. The momentum reversal leaves $T$ unchanged and can be skipped when the final momentum is discarded.

\para{Hamiltonian importance sampling}
In Hamiltonian importance sampling~\cite{nealHIS} each trajectory starts from an independent draw. We keep every endpoint and assign it a weight. Choose a reference density $p_0(x)$ that is easy to sample, set $V_0=-\log p_0$ and draw $y$ from $p_0(x)\mu(v)$. Let $V_{\rm g}$ be a potential chosen to approximate $V$. Following Ref.~\cite{ishida}, we interpolate between the potentials,
\begin{equation}\label{eq:interpolation}
 \mathcal H_\lambda(y)=T(v)+(1-\lambda)V_0(x)+\lambda V_{\rm g}(x),\qquad
 \lambda(t)=t/t_{\rm f},\quad 0\le t\le t_{\rm f}.
\end{equation}
Even for $V_{\rm g}=V$, the endpoint distribution can differ from the target. The weight corrects for this difference and lets us use an inexpensive approximate force~\cite{zhangHMC,forceMatch}. Let $y'=\mathcal T(y)$ be the invertible numerical map and $J(y)=|\det D\mathcal T(y)|$ its volume factor. A change of variables gives the joint endpoint density $Q$ and the importance weight~\cite{lechner},
\begin{equation}\label{eq:jointweight}
 Q(y')=\frac{p_0(x)\mu(v)}{J(y)},\qquad
 w(y')=\frac{p(x')\mu(v')}{Q(y')}
       =J(y)\frac{p(x')\mu(v')}{p_0(x)\mu(v)}.
\end{equation}
Only the numerator requires the full potential $V$ at $x'$. For observables of position alone, the momentum integrates out since $\int\dd v'\,Q(x',v')w(y')=p(x')$. An unknown normalization of $p$ cancels in Eq.~\eqref{eq:probability}.

\para{Integration with a Gaussian reference}
Take $V_0(x)=|x|^2/2$ and $T(v)=|v|^2/2$. The reference dynamics consist of unit-frequency oscillators, which we integrate exactly~\cite{beskos}. The remaining potential $\Delta V_\lambda=\lambda(V_{\rm g}-V_0)$ changes the momentum. Divide the trajectory into $N$ steps of duration $\varepsilon=t_{\rm f}/N$ and write $\lambda_j=j/N$. With $c=\cos\varepsilon$ and $s=\sin\varepsilon$, step $j=0,\ldots,N-1$ consists of
\begin{equation}\label{eq:hmcstep}
\begin{aligned}
 v&\gets v-\tfrac{\varepsilon}{2}\nabla_x\Delta V_{\lambda_j}(x),\\
 (x,v)&\gets(cx+sv,cv-sx),\\
 v&\gets v-\tfrac{\varepsilon}{2}\nabla_x\Delta V_{\lambda_{j+1}}(x).
\end{aligned}
\end{equation}
The second momentum update uses the force at the rotated position. Each shift and rotation preserves volume, so $J=1$ for a sequence of these steps.

\subsection*{Sampling the physical field}

\hypertarget{sm:quartic}{}\para{Choice of potentials}
We now identify $x_i=\sqrt{2\alpha_i}\,\phi_i^{<}$ with the low modes in units of their free standard deviations and take $T(v)=|v|^2/2$. The reference $p_0$ is the free vacuum density and the target $p$ is $P_\theta$ in these coordinates. Equations~\eqref{eq:regvar} and~\eqref{eq:g} give, up to additive constants in the potentials,
\begin{equation}\label{eq:guide}
\begin{aligned}
 p_0(x)&\propto\e^{-|x|^2/2}, & V_0(x)&=\tfrac12|x|^2,\\
 p(x)&\propto |g_\theta(\phi^{<})|^2, & V(x)&=V_0(x)+2\operatorname{Re}U_\theta(\phi^{<}).
\end{aligned}
\end{equation}
To reduce the cost per step we approximate $\operatorname{Re}U_\theta$ by a real function $U_{\rm g}$ during the trajectory. The potential in Eq.~\eqref{eq:interpolation} and the force in Eq.~\eqref{eq:hmcstep} then follow from
\[
 V_{\rm g}(x)=V_0(x)+2U_{\rm g}(\phi^{<}),\qquad
 \Delta V_\lambda(x)=2\lambda U_{\rm g}(\phi^{<}).
\]
We draw $y=(x,v)$ from independent standard Gaussians. At the endpoint $y'=(x',v')$, Eq.~\eqref{eq:jointweight} gives the field and weight of sample $s$ in Eq.~\eqref{eq:probability},
\begin{equation}\label{eq:weight}
 \phi_{i,s}^{<}=\frac{x'_i}{\sqrt{2\alpha_i}},\qquad
 w_s\propto J(y)\exp\!\left[\tfrac12(|y|^2-|y'|^2)-2\operatorname{Re}U_\theta(\phi_s^{<})\right].
\end{equation}
Thus each trajectory needs only one evaluation of the full $U_\theta$. The constant Jacobian from $x'$ to $\phi_s^{<}$ cancels in the normalized average.

\para{Evaluating the wave functional}
Each energy denominator in Eq.~\eqref{eq:expansion} separates into factors for the individual modes under a Laplace transform,
\[
 \frac{1}{E_I^k}=\int_0^\infty\!\dd s\,\frac{s^{k-1}}{(k-1)!}\prod_{i\in I}\e^{-s\Omega_i}.
\]
At each quadrature point $s$ we transform $\chi_s$ of Eq.~\eqref{eq:laplace} to position space and integrate its normal-ordered powers over $\Sigma$.

\hypertarget{sm:map}{}\para{Force along the trajectory}
We use a simpler $U_{\rm g}$ in Eq.~\eqref{eq:hmcstep}. It acts on a subset $L_{\rm g}\subseteq L$ and consists of a diagonal quadratic term and four quartic integrals. Each integral uses a filtered field with a cutoff that depends on $s$,
\[
 \sum_{i\in L_s}\e^{-s(\Omega_i-\mu)}\chi_iY_i,\qquad L_s\subseteq L_{\rm g},\qquad s=0.015,\ 0.09,\ 0.28,\ 0.75 .
\]
For the five radii in Sec.~\hyperref[sm:sec2]{S2}, $L_{\rm g}$ extends through $\ell=10,12,15,18,20$, respectively. The first two filters use all of $L_{\rm g}$. The last two have cutoffs $\ell=6,8,9,10,12$ and $5,6,7,8,9$, respectively. On the torus $L_{\rm g}$ has $n_x^2+n_y^2\le32$ and the four cutoffs on $\max(|n_x|,|n_y|)$ are $4,4,3,2$. Modes outside $L_{\rm g}$ keep their free distribution.

\para{Rescaling the low modes}
The lowest modes have broader distributions than in the free vacuum. We rescale $x_i\gets d_i x_i$ after the Gaussian draw and $x_i\gets d_i' x_i$ at the endpoint, with $d_i,d_i'>0$. The initial potential becomes $\tfrac12\sum_i x_i^2/d_i^2$. Keeping the oscillator rotation in Eq.~\eqref{eq:hmcstep} gives
\begin{equation}\label{sm:eq:stepforce}
 \Delta V_\lambda(x)=\frac{1-\lambda}{2}\sum_i(d_i^{-2}-1)x_i^2+2\lambda U_{\rm g}(\phi^{<}),
 \qquad J(y)=\prod_i d_i d_i' .
\end{equation}
In Eq.~\eqref{eq:weight}, $y$ is the draw before rescaling and $y'$ is the endpoint after both rescalings. We use $N=22$ steps and $t_{\rm f}=5$. At each interior point we combine the two half updates of $v$ in Eq.~\eqref{eq:hmcstep} at the same $x$. The endpoints retain a half update each. For $K=17$ we cap the norm of each resulting increment at $\sqrt{|L_{\rm g}|}$. The increment depends only on $x$, so the update still has unit Jacobian.

For the $K=13$ sphere spectrum we use the uncapped updates with $d_i=1.40,1.13$ for $\ell=0,1$. Three of every four batches also use $d_i'=1.23,1.12,1.045$ for $\ell=0,1,2$. Each batch uses its own $Q$ in Eq.~\eqref{eq:jointweight}. All unspecified factors are one.

For $K=17$ we use two independent streams of equal size at each radius. Each starts with 8192 pilot fields. The sphere pilots use the same two rescalings as at $K=13$, with $Q$ in Eq.~\eqref{eq:jointweight} the $1:3$ mixture of their endpoint densities. The torus pilots use $d_i=1.42,1.10$ on the zero mode and first shell and $d_i'=1+0.13\e^{-1.2q_i}$ on the lowest 21 real modes.

In each stream we average $(x_i')^2$ over the weighted pilots and modes in $L_{\rm g}$ at fixed $q_i$ to obtain $u(q_i)$. Subsequent draws use $d_i=d_i'=\max(1,u(q_i))^{1/4}$ on these modes. We exclude the pilots from spectral measurements.

\subsection*{Vacuum optimization and spectral measurements}

\para{Numerical evaluation of the inverse energies}
The quadratic terms in Eq.~\eqref{eq:expansion} are diagonal. For $d=4,6$ we fit $(d\mu/E)^k$ to a sum of exponentials $\e^{-s(E-d\mu)}$. We multiply both sides by $E$ and use 1000 logarithmically spaced energies from $d\mu$ to $d\max_{i\in L}\Omega_i$. For $d=4$, $k=1$ we constrain the weights to be nonnegative to preserve the positive quartic term of Sec.~\hyperlink{sm:guard}{S1}. We use 36 logarithmically spaced nodes $s$ from $10^{-4}$ to 14 for the two spectra in Table~\ref{sm:tab:settings} and 28 from $0.00035$ to 13 for the other spheres.

For $\mathcal W[U_{*,0}]$ we sum over Wick contractions between the two differentiated factors in Eq.~\eqref{eq:polynomials}. We drop the constant and divide each remaining product by the total energy of its uncontracted modes. We expand the dependence on the energy of each factor in exponentials with logarithmically spaced nodes from $0.0013$ to $10.5$ (Table~\ref{sm:tab:settings}). For degrees two through five we use 135 logarithmically spaced energies per degree and a relative singular-value cutoff of $2\times10^{-8}$. We evaluate $-\mathcal L\mathcal W[U_{*,0}]$ by subtracting the free mean from $\tfrac12\sum_{i\in L}A_i(\partial_i U_{*,0})^2$.

\para{Averaging over the high modes}
At fixed $\phi^{<}$ we integrate over the Gaussian high modes in Eq.~\eqref{eq:band}. We use the free covariance to fit the vacuum and select the excitation subspaces. For the final projected Hamiltonian we use $\beta_i$ from the three-point rule~\eqref{sm:eq:quad}. The change in $\avg{\chi^2}$ is
\[
 \Delta C=\frac{1}{|\Sigma|}\sum_{i\notin L}\frac{1}{A_i^2}
 \left(\frac{1}{2\beta_i}-\frac{1}{2\alpha_i}\right).
\]
Normal ordering the low field in its free vacuum gives
\[
 \overline{{:}\chi^2{:}}={:}\chi_L^2{:}+\Delta C,\qquad
 \overline{{:}\chi^4{:}}={:}\chi_L^4{:}+6\Delta C\,{:}\chi_L^2{:}+3(\Delta C)^2.
\]
Thus the projected Hamiltonian changes by $(g/2)\Delta C\,\partial_m H$ and a constant that cancels in gaps.

\hypertarget{sm:optimization}{}\para{Vacuum optimization}
The local energy $H_{\rm loc}=\overline{(H\Phi_\theta)/\Phi_\theta}$ is constant for an eigenstate. To initialize the twelve coefficients $b=(b_{dk})$ in Eq.~\eqref{eq:expansion}, we start from $b=0$ and take ten regularized Gauss--Newton steps. At each step we linearize the local energy of the polynomial ansatz in $b$, minimize its weighted variance and update the weights.

We then minimize the energy by correlated sampling~\cite{kentVMC}. At fixed reference parameters $\theta$, changing to $\theta'$ multiplies the wave functional by the real ratio $r=g_{\theta'}(\phi^{<})/g_\theta(\phi^{<})$ up to normalization. Integrating the kinetic term by parts gives
\begin{equation}\label{eq:rayleigh}
 E(\theta')=\frac{\bra{\Phi_\theta}rHr\ket{\Phi_\theta}}{\bra{\Phi_\theta}r^2\ket{\Phi_\theta}}
 =\frac{\big\langle r^2 H_{\rm loc}+\tfrac12\sum_{i\in L}A_i(\partial_i r)^2\big\rangle_{P_\theta}}
 {\avg{r^2}_{P_\theta}} .
\end{equation}
We reuse the fields, weights and local energies at $\theta$ throughout each minimization. First we optimize $U_{\theta,0}$ and construct $\mathcal W[U_{*,0}]$ once. Starting from $U_{*,0}$ and $c=0$, we then vary all thirteen coefficients in Eq.~\eqref{eq:corrected}. Both minimizations include the factor of Sec.~\hyperlink{sm:guard}{S1} and use BFGS with the coefficients rescaled by the mean kinetic matrix of the basis gradients.

\hypertarget{sm:spectra}{}\para{Spectral measurements}
For the basis states $f_a\Phi_\theta$ in Eq.~\eqref{eq:excitation}, the product rule gives the matrices in Eq.~\eqref{eq:ritz},
\begin{equation}\label{eq:localmatrix}
\begin{aligned}
 \langle f_a|f_b\rangle &= \avg{f_a^* f_b}_{P_\theta},\\
 \bra{f_a}H\ket{f_b}
 &=\Big\langle f_a^*\Big[f_b H_{\rm loc}-\sum_{i\in L} A_i\big(
 \tfrac12\partial_i^2 f_b+\partial_i f_b\,\partial_i\log g_\theta\big)\Big]\Big\rangle_{P_\theta}.
\end{aligned}
\end{equation}
Selecting states by their measured energies favors downward fluctuations. We select up to eight low-energy directions per sector on $12\,288$ fields and measure both matrices in their span on independent fields. We symmetrize the Hamiltonian matrix, average over spin components or symmetry-related momenta and rediagonalize. To fit the vacuum we use all $12\,288$ selection fields for the spectra in Table~\ref{sm:tab:settings} and the first 4096 for the other spheres.

The vacuum sector includes the constant $f=1$. We measure gaps from the lowest eigenvalue $E_0$ in this sector, allowing $\Phi_\theta$ to mix with the other basis states. The fidelity in Sec.~\hyperref[sm:sec4]{S4} refers to $\Phi_\theta$ before diagonalization.

\para{Three-point functions}
For each eigenvector $v^{(j)}$ normalized in the overlap matrix, write $f^{(j)}=\sum_a v_a^{(j)}f_a$ and $\Psi_j=f^{(j)}\Phi_\theta$. This includes $j=0$. Let $\overline O$ be the high-mode average of a field insertion at fixed $\phi^{<}$. On the same fields used for the gaps we evaluate
\[
 \bra{\Psi_m}O\ket{\Psi_n}=\avg{f^{(m)*}\overline O f^{(n)}}_{P_\theta}
\]
for $\phi_{00}$ and $(\chi^2)_{00}$ in Eq.~\eqref{eq:ope}. In each jackknife sample we omit the same block of 512 fields from all sectors, recompute the eigenvectors and form the ratios at fixed mass, $\Phi_\theta$ and selected subspaces.

\section*{S4. Estimating the vacuum fidelity}\label{sm:sec4}

We start with the first term in Eq.~\eqref{eq:resbound}. The partition function $Z(\tau)$ and the mean $e$ of $D_H=H-E_*$ determine $\gamma$ by Eq.~\eqref{eq:threshold}. We measure $e$, $C(0)$ and $C(t)$ in $\ket{\widetilde\psi_\theta}$, with the high modes in their free vacuum.

\para{Vacuum-sector partition function}
On the sphere we project onto $\mathbb Z_2$-even scalars. On the torus we project onto $\mathbb Z_2$-even states invariant under translations along $x$ and a half-period translation along $y$.

Each symmetry $h$ in the projection imposes $\phi(\tau)=h\phi(0)$. Summing over free oscillator occupations, with $\Omega=\operatorname{diag}(\Omega_i)$ and normalized group measure $\dd h$, gives
\begin{equation}\label{eq:twist}
 Z_{0,h}(\tau)=\frac{1}{\det(1-h\e^{-\tau\Omega})},\qquad
 Z(\tau)=\int\dd h\,Z_{0,h}(\tau)\,\mathbb E_{0,h}\!\left[\e^{-I_\tau}\right].
\end{equation}
Here $\mathbb E_{0,h}$ averages over free paths with this boundary condition and $I_\tau=\int_0^\tau\dd s\,[\mathcal V(\phi(s))-E_*]$. We reweight each sampled path by the ratio of the free path density to the proposal density.

\hypertarget{sm:division}{}\para{Equal-time averages}
Averaging over the free high modes leaves only Wick products of low modes, so $\overline{\mathcal V}=r_\Sigma V_2/2+gV_4/4!$. Equation~\eqref{eq:localenergy} gives
\[
 R_L(\phi^{<})=\overline{\mathcal V}-E_*-\mathcal L U_\theta
 -\tfrac12\sum_{i\in L}A_i(\partial_i U_\theta)^2 .
\]
Sampling with the weights in Eq.~\eqref{eq:weight} gives $e=\avg{R_L}_{P_\theta}$ and $C(0)=\avg{R_L^2}_{P_\theta}$. We reuse the sphere fields from Fig.~\ref{fig:spectra}(a) and draw $16\,384$ torus fields with the pilot proposal of Sec.~\hyperref[sm:sec3]{S3}. The upper limits on $Z(\tau)$ and $e$ fix $\gamma$ and hence $a$ and $b_0$ as in End Matter~\hyperlink{end:fidelity}{B}.

\hypertarget{end:paths}{}\para{Correlation at positive time}
In Eq.~\eqref{eq:lowcorr} each end of the open path contributes $R_L\e^{-U_\theta}\Phi_{\rm free}$. Write $\mathbb E_0[X]=Z_0^{\rm op}(t;X)$ for the free path integral of End Matter~\hyperlink{end:residual}{B} and evaluate $R_L(s)$ and $U_\theta(s)$ on $\phi^{<}(s)$. Then
\begin{equation}\label{eq:openpaths}
 C(t)=\frac{\mathbb E_0[R_L(0)R_L(t)\e^{-U_\theta(0)-U_\theta(t)-I_t}]}
 {\mathbb E_0[\e^{-2U_\theta(0)}]},\qquad
 \mathbb E_0[\phi_i(s)\phi_j(s')]=\frac{\delta_{ij}}{2\alpha_i}\e^{-\Omega_i|s-s'|}.
\end{equation}
The denominator normalizes $\ket{\widetilde\psi_\theta}$. Given the midpoint $\phi(t/2)$, the two free half paths are independent and have the same law from the midpoint to either end. Over an interval $u$ each mode evolves to a Gaussian with mean $\e^{-\Omega_i u}\phi_i$ and variance $(1-\e^{-2\Omega_i u})/(2\alpha_i)$. We shift the means of the lowest modes and include the Gaussian density ratios.

We draw 64 half paths per midpoint. Each distinct pair contributes to the numerator with one midpoint weight and both half-path weights. We estimate the denominator from the same endpoints and take the ratio after summing over midpoints. Pairs share half paths, so we estimate errors across independent midpoints.

\hypertarget{end:time}{}\para{Time integration}
On a fixed path let $I$ be a Riemann sum for $I_t$ with a uniform random offset within one step $h_t$. Then $\mathbb E_{\rm off}I=I_t$. With a second independent offset giving $I'$, convexity gives
\begin{equation}\label{sm:eq:offset}
 \mathbb E_{\rm off}\!\left[\e^{-I}(1+I-I')\right]\le\e^{-I_t}
 \le\mathbb E_{\rm off}\!\left[\e^{-I}\right].
\end{equation}
For the lower bound, average over $I'$ first and use the tangent to $\e^{-x}$ at $x=I$. For the upper bound use Jensen's inequality. On open paths we measure each offset from the midpoint on both halves and symmetrize in $I,I'$. An upper estimate of Eq.~\eqref{eq:openpaths} requires the upper bound for $R_L(0)R_L(t)\ge0$ and the lower bound otherwise. For $Z(\tau)$ only the upper bound is needed. Symmetry makes the closed-path average independent of the grid origin.

\para{Modes omitted from the path integral}
Open paths sample all modes in $L$. For $Z(\tau)$ we sample through $\ell=33$ on the sphere and $\max(|n_x|,|n_y|)=13$ on the torus. We bound the average of $\e^{-I_t}$ over the remaining free modes at fixed sampled path.

Let $X=\mathsf K^{1/2}z$ collect the omitted amplitudes of $\chi$ on the grid, with covariance $\mathsf K$ and standard Gaussian $z$. Write $F(z)=I$ for one shifted sum. The interaction density has second derivative $r_\Sigma+g(\chi^2-C_\Sigma)/2$. Thus, with $\|\mathsf K\|$ the operator norm,
\[
 \nabla^2 F\ge-\kappa\mathbf 1,\qquad
 \kappa=h_t\|\mathsf K\|\max(0,gC_\Sigma/2-r_\Sigma).
\]
For $\kappa<1$, averaging over $z$ gives
\begin{equation}\label{sm:eq:tail}
 -\mathbb E F\ \le\ \log\mathbb E\,\e^{-F}
 \ \le\ -\mathbb E F+\frac{\mathbb E|\nabla F|^2}{2(1-\kappa)} .
\end{equation}

To prove Eq.~\eqref{sm:eq:tail}, first keep finitely many modes. Map the standard Gaussian $\nu$ to $\rho\propto\e^{-F}\nu$ by matching successive conditional quantiles. The map $T$ has a triangular Jacobian with positive diagonal. For $v=T(z)-z$, Gaussian integration by parts gives the relative entropy
\[
 D(\rho\Vert\nu)=\mathbb E_\nu\!\left[\tfrac12|v|^2+
 \operatorname{tr}(DT-\mathbf 1)-\log\det DT\right]\ge\tfrac12\mathbb E_\nu|v|^2 .
\]
Expanding $F(z+v)$ with the lower bound on its Hessian gives
\[
 \log\mathbb E_\nu\e^{-F}
 =-\mathbb E_\nu F(T(z))-D(\rho\Vert\nu)
 \le -\mathbb E_\nu F+\mathbb E_\nu\!\left[-\nabla F\cdot v-\tfrac{1-\kappa}{2}|v|^2\right].
\]
Completing the square gives the upper bound. Jensen's inequality gives the lower bound. The bounds extend to infinitely many modes since $\chi$ has finite variance and the interaction is bounded below.

To evaluate Eq.~\eqref{sm:eq:tail}, write $F(z)=f(X)$. Then $\mathbb E|\nabla F|^2\le\|\mathsf K\|\mathbb E|\nabla_X f|^2$. At each time slice $\nabla_X f$ is $h_t$ times the projection of $(r_\Sigma-gC_\Sigma/2)\chi+g\chi^3/6$ onto the omitted modes. We need Gaussian moments only through degree six.

Let $d$ bound the omitted variances $1/(2\alpha_i A_i^2)$ from above and $\omega$ the corresponding frequencies from below. Summing the correlations in Eq.~\eqref{eq:openpaths} on a uniform grid gives $\|\mathsf K\|\le d\coth(\omega h_t/2)$. This holds for closed paths since each periodic image carries an orthogonal transformation. For two half grids we add $d$ since points can meet at the midpoint.

For the lower bound on an open path, we first apply Jensen's inequality to the omitted modes and then Eq.~\eqref{sm:eq:offset} to the mean actions. For the upper bound, Eq.~\eqref{sm:eq:tail} bounds the mean of each shifted exponential. On the sphere we average the two upper bounds. On the torus we apply Jensen's inequality to $(I+I')/2$ and Cauchy--Schwarz to $\e^{-I/2}\e^{-I'/2}$, giving the geometric mean of the two upper bounds.

\hypertarget{end:highres}{}\para{High-mode contribution to the excited-state amplitudes}
Write $W=\mathcal V-\overline{\mathcal V}$ for the interaction terms that excite high modes. With $x_\nu=E_\nu-E_*$ the second term of Eq.~\eqref{eq:resbound} satisfies
\[
 \delta_{\rm high}^2=\sum_{\nu>0}\frac{|\bra\nu W\ket{\widetilde\psi_\theta}|^2}{x_\nu^2}.
\]
Each Wick product in $W$ contains a high mode, so its free excitation energy satisfies $E_I\ge\omega_L=\min_{i\notin L}\Omega_i$. Set $B=\mathcal R W$ to divide each product by $E_I$ [Eq.~\eqref{eq:full}]. Since $W$ has zero free mean, $\mathcal L B=W$. The product rule gives

\[
 D_H(B\widetilde\psi_\theta)=\big(W+BR_L+BW+D_U B\big)\widetilde\psi_\theta,\qquad
 D_U B=\sum_{i\in L}A_i(\partial_i U_\theta)\partial_i B .
\]
Projecting onto $\bra\nu$ and dividing by $x_\nu$ gives
\[
 \frac{\bra\nu W\ket{\widetilde\psi_\theta}}{x_\nu}
 =\bra\nu B\ket{\widetilde\psi_\theta}
 -\frac{\bra\nu(BR_L+BW+D_U B)\ket{\widetilde\psi_\theta}}{x_\nu}.
\]
We use $x_\nu\ge\gamma$ in the last term. With $\|Y\|_{\widetilde\psi_\theta}=\|Y\ket{\widetilde\psi_\theta}\|$, the triangle inequality gives
\begin{equation}\label{sm:eq:high}
 \delta_{\rm high}\le\|B\|_{\widetilde\psi_\theta}
 +\frac{\|BR_L\|_{\widetilde\psi_\theta}+\|BW\|_{\widetilde\psi_\theta}
 +\|D_U B\|_{\widetilde\psi_\theta}}{\gamma}.
\end{equation}

Write $W(s)$ for $W$ with each Wick product multiplied by $\e^{-sE_I}$. For $s\ge0$ drawn from $\omega_L\e^{-s\omega_L}$, we have $B=\int_0^\infty\dd s\,W(s)=\mathbb E_s[\e^{s\omega_L}W(s)/\omega_L]$. By Jensen's inequality we can bound each squared norm by averaging the corresponding squared norm at fixed $s$. We contract the free high modes and sample $\phi^{<}$ with Eq.~\eqref{eq:weight}.

At fixed $\phi^{<}$ the high-mode norms obey $\|BW\|_2^2\le\|B\|_4^2\|W\|_4^2$. For $Y=\sum_k Y_k$ with $Y_k$ of Wick degree $k$ in the high modes, Gaussian hypercontractivity gives $\|Y\|_4^2\le\sum_k3^k\|Y_k\|_2^2$.

\para{Gaussian overlap}
The states $\ket{\psi_\theta}$ and $\ket{\widetilde\psi_\theta}$ share the same low-mode factor. Each high mode contributes $2\sqrt{\alpha_i\beta_i}/(\alpha_i+\beta_i)$ to their squared overlap $1-\delta_\theta^2$. Thus
\begin{equation}\label{sm:eq:gauss}
 -\log(1-\delta_\theta^2)=-\frac12\sum_{i\notin L}\log(1-z_i^2),\qquad
 z_i=\frac{\beta_i-\alpha_i}{\beta_i+\alpha_i}
 =\left(\frac{\sqrt{q_i+\Lambda^2}-\sqrt{q_i+\mu^2}}
 {\sqrt{q_i+\Lambda^2}+\sqrt{q_i+\mu^2}}\right)^7 ,
\end{equation}
where the last equality follows from Eq.~\eqref{sm:eq:quad}. Hence $z_i\le[(\Lambda^2-\mu^2)/(4q_i)]^7$.

On the sphere take $k=\ell$ and on the torus $k=\max(|n_x|,|n_y|)$. For shells $k\ge k_0$ outside $L$, the multiplicity is at most $Mk$ and $q_i\ge ck^2$, with $(k_0,M,c)=(73,3,1/R^2)$ and $(25,8,\pi/R^2)$, respectively. Since $-\tfrac12\log(1-z_i^2)\le z_i^2$ on these shells, the integral test gives
\[
 \delta_\theta^2\le M\left(\frac{\Lambda^2-\mu^2}{4c}\right)^{14}
 \sum_{k\ge k_0}k^{-27}
 \le M\left(\frac{\Lambda^2-\mu^2}{4c}\right)^{14}k_0^{-27}\left(1+\frac{k_0}{26}\right).
\]

\begin{table*}[htbp]
\caption{Fidelity estimates for the two vacua in Fig.~\ref{fig:spectra}. The upper limits $Z_U$ and $e_U$ give $\gamma$ by Eq.~\eqref{eq:threshold}. We give one-sided upper limits for $C(0)$, $C(t)$ and the four squared norms. The last three rows are the terms in Eq.~\eqref{eq:resbound}.}\label{tab:fid}
\begin{ruledtabular}
\begin{tabular}{lcc}
 & Sphere, $R=3$ & Torus, $R=2$\\\hline
Paths for $Z(\tau)$, intervals per path & $25\,600,\ 240$ & $25\,600,\ 160$\\
Additional paths for the omitted modes in $Z(\tau)$ & $7680$ & ---\\
Fields for $e$ and $C(0)$, fields per block & $24\,576,\ 512$ & $16\,384,\ 512$\\
Independent midpoints & $128$ & $128$\\
Half paths per midpoint, intervals per half path & $64,\ 64$ & $64,\ 40$\\\hline
$E_*$ & $-1.806$ & $-0.825$\\
$\tau$, $t$ & $3.30$, $1.36$ & $2.64$, $0.80$\\
$Z_U$ & $1.41052$ & $1.32738$\\
$10^3 e_U$ & $1.2070$ & $-0.7095$\\
$\gamma$ & $0.26688$ & $0.42514$\\
$a$, $b_0$ & $0.0221532,\ 20.1840$ & $0.0073957,\ 7.7741$\\
$10^4 C(0)$ & $10.6762$ & $7.7895$\\
$10^6 C(t)$ & $36.7963$ & $10.4353$\\
$10^8\|B\|_{\widetilde\psi_\theta}^2$ & $6.3547$ & $6.3592$\\
$10^{11}\|BR_L\|_{\widetilde\psi_\theta}^2$ & $9.1020$ & $8.4504$\\
$10^8\|BW\|_{\widetilde\psi_\theta}^2$ & $1.3927$ & $1.0376$\\
$10^8\|D_U B\|_{\widetilde\psi_\theta}^2$ & $2.5378$ & $2.7997$\\\hline
$\sqrt{a C(0)+b_0 C(t)}$ & $0.027683$ & $0.009321$\\
Upper bound on $\delta_{\rm high}$ & $0.001327$ & $0.000907$\\
Upper bound on $\delta_\theta$ & $1.66\times10^{-14}$ & $4.23\times10^{-14}$\\
\end{tabular}
\end{ruledtabular}
\end{table*}

\hypertarget{end:stat}{}\para{One-sided estimates}
For a ratio of means, we measure the numerator $Y$ and denominator $X$ on the same $N$ independent blocks. The upper limit $u$ solves
\[
 \overline{Y-uX}+t_{0.9975,\,N-1}\operatorname{SE}(Y-uX)=0 .
\]
The bar denotes the mean, $\operatorname{SE}$ its standard error and $t_{p,\nu}$ the Student quantile. Pairing $Y$ and $X$ retains their covariance. For a single mean we set $X=1$. A block contains 40 paths for $Z(\tau)$, 512 fields for equal-time averages or all half paths from one midpoint for $C(t)$.

For each geometry we need upper limits on $Z$, $e$, $C(0)$, $C(t)$ and the four squared norms in Eq.~\eqref{sm:eq:high}. For $Z$ on the sphere we add separate limits for the sampled modes and the correction from the omitted modes. This gives nine limits on the sphere and eight on the torus. At nominal coverage the union bound gives a joint failure probability of at most $17\times0.0025=4.25\%$.

We add the last three rows of Table~\ref{tab:fid} at full precision and subtract the square of the sum from one to obtain Eq.~\eqref{eq:fidelity}. The largest block contributes $36\%$ of the estimated variance of $C(0)$ on the sphere and $27\%$ on the torus. For $C(t)$ the corresponding shares are $85\%$ and $26\%$. Doubling the statistical margins gives estimated fidelity lower bounds of $99.8028\%$ and $99.9806\%$, respectively.

\section*{S5. A two-parameter vacuum in the zero-width limit}\label{sm:alternatives}
\hypertarget{sm:twovac}{}We keep the zero-width limit of Sec.~\hyperref[sm:sec1]{S1} and simplify the low-mode factor. On the sphere we fix the Gaussian factors of Eqs.~\eqref{eq:band} and~\eqref{eq:g} and vary only two coefficients,
\begin{equation}\label{sm:eq:twopar}
 U_\theta=a\int_{\sph}\dd A\,{:}X_{3/2}^2{:}
       +b\int_{\sph}\dd A\,{:}X_{1/4}^4{:},
 \qquad X_p(\mathbf r)=\sum_{i\in L}\left(\frac{\mu}{\Omega_i}\right)^p\chi_iY_i(\mathbf r).
\end{equation}
We chose the two powers from a set of trial filters. Normal ordering uses the free variance of each $X_p$. For $b>0$ the quartic alone ensures normalizability for all $a$, so we omit the extra factor of Sec.~\hyperlink{sm:guard}{S1}.

At $R=3$ and $m_{\sph}=0.235$ we obtain $a=-0.13753265$ and $b=0.83118785$. We take $L$ to contain the modes with $\ell\le72$. For higher modes we use eight fixed terms in $D_i$ [Eq.~\eqref{eq:gaussian}]. We hold the vacuum fixed and solve Eq.~\eqref{eq:ritz} in its orthogonal complement at $K=13$. Figure~\ref{sm:fig:twopar} shows 19 odd and 19 even multiplets with $3G_a/G_T<6$, as in Fig.~\ref{fig:spectra}(a).

\setcounter{figure}{0}
\renewcommand{\thefigure}{S\arabic{figure}}
\renewcommand{\theHfigure}{supp.\arabic{figure}}
\begin{figure*}[!h]
\centering
\includegraphics{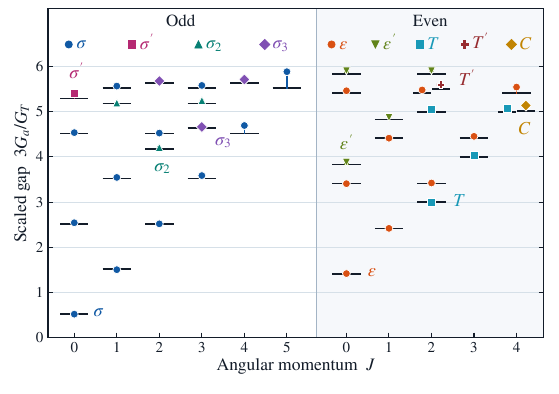}
\caption{Sphere spectrum with the two-parameter vacuum of Eq.~\eqref{sm:eq:twopar}. Symbols and colors follow Fig.~\ref{fig:spectra}(a). Black bars mark CFT dimensions. We select the excitation subspaces on $16\,384$ fields and measure the gaps on $196\,608$ independent fields. Error bars give one jackknife standard error.}
\label{sm:fig:twopar}
\end{figure*}

\section*{S6. Sampling the auxiliary fields at finite width}\label{sm:sec6}
\hypertarget{sm:auxmethod}{}At finite width we can integrate out $\phi$ and sample the auxiliary fields $u,u'$ in the ket and bra. Let $S_\theta$ be the action in Eq.~\eqref{eq:state}. For real couplings and $B_i>0$, set $J_i=j_i(u)+j_i(u')$. Completing the square gives
\[
 -B_i\phi_i^2+J_i\phi_i=-B_i\left(\phi_i-\frac{J_i}{2B_i}\right)^2+\frac{J_i^2}{4B_i}.
\]
The norm thus gives a positive density for $u,u'$. At fixed $u,u'$ the physical modes are independent Gaussians,
\begin{equation}\label{sm:eq:auxP}
 P_\theta(u,u')\propto\exp\!\left[-S_\theta[u]-S_\theta[u']+\sum_i\frac{J_i^2}{4B_i}\right],
 \qquad \phi_i\mid u,u'\sim\mathcal N\!\left(\frac{J_i}{2B_i},\frac{1}{2B_i}\right).
\end{equation}
We evaluate polynomial insertions by Wick contraction in this Gaussian. For complex couplings the bra contributes the complex conjugate and the auxiliary-field weight can have a phase.

In the HMC notation of Sec.~\hyperlink{sm:sampling}{S3}, $x=(u,u')$. To reuse samples as $S_\theta$ varies, we hold $j_i$ and $B_i$ fixed and sample Eq.~\eqref{sm:eq:auxP} with a fixed action $S_{\rm p}$. The potential and importance weight are
\[
 V(x)=S_{\rm p}[u]+S_{\rm p}[u']-\sum_i\frac{J_i^2}{4B_i},\qquad
 w(x)=\e^{-\delta S[u]-\delta S[u']},\qquad \delta S=S_\theta-S_{\rm p}.
\]
We draw fresh Gaussian momenta for each trajectory and use the Metropolis test of Sec.~\hyperlink{sm:sampling}{S3}. Averaging with $w$ restores the desired action $S_\theta$.

\clearpage
\para{Local auxiliary potential}
On the $R=3$ sphere we supplement the eight Gaussian fields of Sec.~\hyperref[sm:alternatives]{S5} with two real auxiliary fields $u_1,u_2$. We retain their modes with $\ell\le36$ and use the local action
\begin{equation}\label{sm:eq:auxV}
 S_\theta[u]=\int_{\sph}\dd A\left[\frac12\sum_{a=1}^2
 \left(|\nabla u_a|^2+s_a u_a^2\right)+V_\theta(u)\right],
 \qquad V_\theta(u)=\sum_{d=2,4}\sum_{m=0}^{d}c_{dm}u_1^m u_2^{d-m}.
\end{equation}
We vary the three quadratic and five quartic coefficients $c_{dm}$, keeping the quartic form nonnegative.
After integrating out the eight Gaussian fields, we use Eq.~\eqref{eq:state} with
\begin{equation}\label{sm:eq:auxb}
 j_i(u)=\sum_{a=1}^2 h_a u_{ai},\qquad
 B_i=\Lambda-D_i+\sum_{a=1}^2\frac{h_a^2}{q_i+s_a}
 \qquad (\ell\le36).
\end{equation}
Here $(s_1,s_2)=(4.788869,13.184511)$, $h_a=4\sqrt{s_a}$ and $D_i$ is the eight-term sum in Eq.~\eqref{eq:gaussian}.
For $\ell>36$ we set $j_i=0$ and $B_i=\Lambda-D_i$.
At $V_\theta=0$, integrating out $u_1,u_2$ cancels the last term in $B_i$ and recovers the Gaussian cTNS.
The kernel $B_i$ is spatially nonlocal and stays fixed during the optimization.

\para{Sphere spectrum and three-point functions}
We first fit $V_\theta$ at $m_{\sph}=0.221565$ using $6144$ configurations. We minimize the energy of $\Phi_\theta\sum_{k=0}^6 a_k\phi_{00}^{2k}$ over $a_k$ and $c_{dm}$ with a weak quadratic penalty on the potential coefficients.
We then fix $V_\theta$ and solve Eq.~\eqref{eq:ritz} in each spin and parity sector.
For $p$ factors of $\phi_{00}$ and $n$ modes with $\ell_j>0$, we impose the grade cutoff
$\sum_{j=1}^n(2\ell_j+1)+(p\bmod 2)\le K_{\rm aux}$. We keep degrees $n+p\le10$ ($8$ for $\mathbb Z_2$-even vectors).

\begin{figure*}[!ht]
\centering
\includegraphics{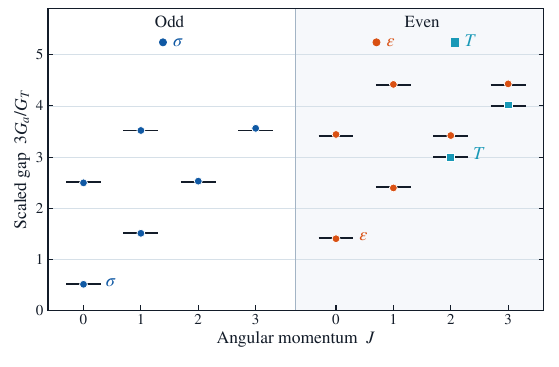}
\caption{Sphere spectrum from auxiliary-field sampling at $R=3$. Symbols and black bars follow Fig.~\ref{fig:spectra}(a).
For $J\le2$ we use $131\,072$ configurations and $K_{\rm aux}=23$ ($22$ for $\mathbb Z_2$-odd spin-two states).
For $J=3$ we use a separate sample of $32\,768$ configurations and $K_{\rm aux}=19$.
Error bars give one jackknife standard error, including the mass uncertainty for $J\le2$.}
\label{sm:fig:auxtowers}
\end{figure*}

We calibrate the mass separately for this ansatz.
At $K_{\rm aux}=21$ we set $3(G_{\partial\sigma}-G_\sigma)/G_T=1$ on seven spheres with $R=2,2.25,\ldots,3.5$.
A fit linear in $1/R^2$ gives $m_{\sph}(3)=0.232018$.
Figure~\ref{sm:fig:auxtowers} shows 14 multiplets in the $\sigma$, $\epsilon$ and $T$ families.
Table~\ref{sm:tab:aux} gives the scalar dimensions and the three OPE estimates from Eq.~\eqref{eq:ope}.

\begin{table*}[!ht]
\caption{Scalar conformal data from auxiliary-field sampling at $R=3$, $m_{\sph}=0.232018$ and $K_{\rm aux}=23$.
We compute the signed relative deviations from the bootstrap~\cite{bootstrap} before rounding.
Parentheses give one jackknife standard error including the mass uncertainty.
At fixed mass the two ensembles of $65\,536$ configurations differ by $3.1$ and $3.7$ combined standard errors in $\Delta_\sigma$ and $\Delta_\epsilon$, respectively.}
\label{sm:tab:aux}
\begin{ruledtabular}
\begin{tabular}{lccc}
 & $R=3$ & Bootstrap & Diff.\ (\%)\\
\hline
$\Delta_\sigma$ & $0.5111(48)$ & $0.518149$ & $-1.37$\\
$\Delta_\epsilon$ & $1.4031(85)$ & $1.412625$ & $-0.68$\\
$\lambda_{\sigma\sigma\epsilon}$ & $1.0492(38)$ & $1.051854$ & $-0.25$\\
$\lambda_{\sigma\epsilon\sigma}$ & $1.0380(70)$ & $1.051854$ & $-1.32$\\
$\lambda_{\epsilon\epsilon\epsilon}$ & $1.502(17)$ & $1.532443$ & $-2.00$\\
\end{tabular}
\end{ruledtabular}
\end{table*}

\end{document}